\documentclass[11pt,letterpaper]{article}
\usepackage[margin=1in]{geometry}
\usepackage{graphicx}
\usepackage{xcolor}
\usepackage{amsmath, amssymb, amsthm}
\usepackage[mathlines]{lineno}
\usepackage[T1]{fontenc}
\usepackage{tgheros}

\usepackage[italic,defaultmathsizes]{mathastext}

\usepackage{ltablex}
\usepackage{booktabs}
\usepackage{caption}
\usepackage{placeins}
\usepackage{setspace}
\keepXColumns

\usepackage{titlesec}
\titleformat*{\section}{\large\bfseries}
\titleformat*{\subsection}{\normalsize\bfseries}
\titlespacing*{\section}{0pt}{1.8em}{0.6em}
\titlespacing*{\subsection}{0pt}{1.3em}{0.4em}

\usepackage[american]{babel}
\usepackage{csquotes}
\usepackage[citestyle=numeric-comp,bibstyle=nature,sorting=none,backend=biber]{biblatex}
\usepackage{hyperref}
\usepackage{nameref}
\addto\extrasamerican{}

\hypersetup{
    colorlinks=true,
    linkcolor=purple,
    filecolor=purple,
    urlcolor=purple,
    citecolor=purple,
    pdfauthor={Alicia M. Chen, Rebecca Saxe, Robert D. Hawkins},
}

\newcommand{\overviewPropNoDescriptionReferSeparated}{0.017}

\newcommand{\overviewPropNoDescriptionReferMixed}{0.010}

\newcommand{\overviewPropNoDescriptionSocialMixed}{0.015}

\newcommand{\overviewPropNoDescriptionSocialFirst}{0.016}
\newcommand{\overviewNGamesReferSeparated}{30}
\newcommand{\overviewNGamesRanToCompletionReferSeparated}{28}
\newcommand{\overviewNGamesCompleteReferSeparated}{13}
\newcommand{\overviewNGamesThreeGroupsReferSeparated}{21}
\newcommand{\overviewNPlayersReferSeparated}{270}
\newcommand{\overviewNRemovedReferSeparated}{48}
\newcommand{\overviewNRemovedNoFaultReferSeparated}{8}
\newcommand{\overviewNGroupsLostReferSeparated}{13}
\newcommand{\overviewNExcludedParticipantsReferSeparated}{1}
\newcommand{\overviewNGamesReferMixed}{30}
\newcommand{\overviewNGamesRanToCompletionReferMixed}{28}
\newcommand{\overviewNGamesCompleteReferMixed}{17}
\newcommand{\overviewNGamesThreeGroupsReferMixed}{24}
\newcommand{\overviewNPlayersReferMixed}{270}
\newcommand{\overviewNRemovedReferMixed}{37}
\newcommand{\overviewNRemovedNoFaultReferMixed}{6}
\newcommand{\overviewNGroupsLostReferMixed}{10}
\newcommand{\overviewNExcludedParticipantsReferMixed}{0}
\newcommand{\overviewNGamesSocialMixed}{30}
\newcommand{\overviewNGamesRanToCompletionSocialMixed}{30}
\newcommand{\overviewNGamesCompleteSocialMixed}{18}
\newcommand{\overviewNGamesThreeGroupsSocialMixed}{20}
\newcommand{\overviewNPlayersSocialMixed}{270}
\newcommand{\overviewNRemovedSocialMixed}{37}
\newcommand{\overviewNRemovedNoFaultSocialMixed}{2}
\newcommand{\overviewNGroupsLostSocialMixed}{10}
\newcommand{\overviewNExcludedParticipantsSocialMixed}{0}
\newcommand{\overviewNGamesSocialFirst}{30}
\newcommand{\overviewNGamesRanToCompletionSocialFirst}{29}
\newcommand{\overviewNGamesCompleteSocialFirst}{15}
\newcommand{\overviewNGamesThreeGroupsSocialFirst}{23}
\newcommand{\overviewNPlayersSocialFirst}{270}
\newcommand{\overviewNRemovedSocialFirst}{41}
\newcommand{\overviewNRemovedNoFaultSocialFirst}{4}
\newcommand{\overviewNGroupsLostSocialFirst}{9}
\newcommand{\overviewNExcludedParticipantsSocialFirst}{1}

\newcommand{\overviewRefPhaseOneReferSeparatedScored}{5{,}983}
\newcommand{\overviewRefPhaseOneReferSeparatedOnTimeRate}{0.954}
\newcommand{\overviewRefPhaseOneReferSeparatedAccuracy}{0.742}
\newcommand{\overviewRefPhaseOneReferSeparatedAccuracyOnTime}{0.778}
\newcommand{\overviewRefPhaseOneReferSeparatedLate}{45}

\newcommand{\overviewRefPhaseOneReferMixedScored}{6{,}212}
\newcommand{\overviewRefPhaseOneReferMixedOnTimeRate}{0.958}
\newcommand{\overviewRefPhaseOneReferMixedAccuracy}{0.753}
\newcommand{\overviewRefPhaseOneReferMixedAccuracyOnTime}{0.786}
\newcommand{\overviewRefPhaseOneReferMixedLate}{23}

\newcommand{\overviewRefPhaseOneSocialMixedScored}{6{,}193}
\newcommand{\overviewRefPhaseOneSocialMixedOnTimeRate}{0.957}
\newcommand{\overviewRefPhaseOneSocialMixedAccuracy}{0.747}
\newcommand{\overviewRefPhaseOneSocialMixedAccuracyOnTime}{0.780}
\newcommand{\overviewRefPhaseOneSocialMixedLate}{36}

\newcommand{\overviewRefPhaseOneSocialFirstScored}{5{,}905}
\newcommand{\overviewRefPhaseOneSocialFirstOnTimeRate}{0.954}
\newcommand{\overviewRefPhaseOneSocialFirstAccuracy}{0.757}
\newcommand{\overviewRefPhaseOneSocialFirstAccuracyOnTime}{0.794}
\newcommand{\overviewRefPhaseOneSocialFirstLate}{24}

\newcommand{\overviewRefPhaseTwoReferSeparatedScored}{5{,}313}
\newcommand{\overviewRefPhaseTwoReferSeparatedOnTimeRate}{0.989}
\newcommand{\overviewRefPhaseTwoReferSeparatedAccuracy}{0.973}
\newcommand{\overviewRefPhaseTwoReferSeparatedAccuracyOnTime}{0.984}
\newcommand{\overviewRefPhaseTwoReferSeparatedLate}{7}

\newcommand{\overviewRefPhaseTwoReferMixedScored}{5{,}481}
\newcommand{\overviewRefPhaseTwoReferMixedOnTimeRate}{0.975}
\newcommand{\overviewRefPhaseTwoReferMixedAccuracy}{0.859}
\newcommand{\overviewRefPhaseTwoReferMixedAccuracyOnTime}{0.880}
\newcommand{\overviewRefPhaseTwoReferMixedLate}{31}

\newcommand{\overviewRefPhaseTwoSocialMixedScored}{5{,}534}
\newcommand{\overviewRefPhaseTwoSocialMixedOnTimeRate}{0.957}
\newcommand{\overviewRefPhaseTwoSocialMixedAccuracy}{0.807}
\newcommand{\overviewRefPhaseTwoSocialMixedAccuracyOnTime}{0.843}
\newcommand{\overviewRefPhaseTwoSocialMixedLate}{15}

\newcommand{\overviewRefPhaseTwoSocialFirstScored}{5{,}351}
\newcommand{\overviewRefPhaseTwoSocialFirstOnTimeRate}{0.962}
\newcommand{\overviewRefPhaseTwoSocialFirstAccuracy}{0.802}
\newcommand{\overviewRefPhaseTwoSocialFirstAccuracyOnTime}{0.833}
\newcommand{\overviewRefPhaseTwoSocialFirstLate}{12}

\newcommand{\overviewSocialPhaseTwoSocialMixedScored}{5{,}534}
\newcommand{\overviewSocialPhaseTwoSocialMixedOnTimeRate}{0.925}
\newcommand{\overviewSocialPhaseTwoSocialMixedAccuracy}{0.796}
\newcommand{\overviewSocialPhaseTwoSocialMixedAccuracyOnTime}{0.861}
\newcommand{\overviewSocialPhaseTwoSocialMixedLate}{35}

\newcommand{\overviewSocialPhaseTwoSocialFirstScored}{5{,}351}
\newcommand{\overviewSocialPhaseTwoSocialFirstOnTimeRate}{0.939}
\newcommand{\overviewSocialPhaseTwoSocialFirstAccuracy}{0.823}
\newcommand{\overviewSocialPhaseTwoSocialFirstAccuracyOnTime}{0.876}
\newcommand{\overviewSocialPhaseTwoSocialFirstLate}{34}

\newcommand{\overviewNSpeakerMessages}{30{,}161}
\newcommand{\overviewNNonReferentialMessages}{338}
\newcommand{\overviewPctNonReferentialMessages}{1.1}
\newcommand{\overviewNLengthFlagged}{7}
\newcommand{\overviewNExcludedParticipants}{2}

\newcommand{\overviewNGames}{120}
\newcommand{\overviewNPlayers}{1080}

\newcommand{\overviewNMessages}{32{,}255}

\newcommand{\overviewNMessageWords}{172{,}297}

\newcommand{\overviewNGamesComplete}{63}
\newcommand{\overviewNGamesThreeGroups}{88}
\newcommand{\overviewNGamesRanToCompletion}{115}

\newcommand{\overviewMinutesMedian}{48}
\newcommand{\overviewMinutesLowerDecile}{34}
\newcommand{\overviewMinutesUpperDecile}{62}

\newcommand{\overviewReshuffleNGroups}{8{,}689}
\newcommand{\overviewReshuffleNTrios}{7{,}779}

\newcommand{\overviewReshuffleNPairs}{910}

\newcommand{\checksLengthEst}{-0.201}

\newcommand{\checksLengthStat}{-15.09}
\newcommand{\checksLengthP}{< .001}
\newcommand{\checksLengthDf}{20.0}
\newcommand{\checksLengthLo}{-0.229}
\newcommand{\checksLengthHi}{-0.173}
\newcommand{\checksAccuracyEst}{0.828}

\newcommand{\checksAccuracyStat}{36.23}
\newcommand{\checksAccuracyP}{< .001}
\newcommand{\checksAccuracyLo}{0.784}
\newcommand{\checksAccuracyHi}{0.873}
\newcommand{\checksAdjacentEst}{0.057}

\newcommand{\checksAdjacentStat}{24.40}
\newcommand{\checksAdjacentP}{< .001}
\newcommand{\checksAdjacentDf}{268.6}
\newcommand{\checksAdjacentLo}{0.052}
\newcommand{\checksAdjacentHi}{0.061}
\newcommand{\checksAccuracyOR}{2.289}
\newcommand{\checksAccuracyORLo}{2.189}
\newcommand{\checksAccuracyORHi}{2.394}

\newcommand{\checksNGamesPermShared}{90}
\newcommand{\checksNGamesSigGSShared}{89}

\newcommand{\primaryNGamesHOneTwo}{86}
\newcommand{\primaryHOneEst}{0.358}
\newcommand{\primaryHOneLo}{0.322}
\newcommand{\primaryHOneHi}{0.395}
\newcommand{\primaryHOneP}{< .001}
\newcommand{\primaryHTwoEst}{0.144}
\newcommand{\primaryHTwoLo}{0.109}
\newcommand{\primaryHTwoHi}{0.180}
\newcommand{\primaryHTwoP}{< .001}
\newcommand{\primaryHOneStat}{19.63}
\newcommand{\primaryHOneDf}{82}
\newcommand{\primaryHTwoStat}{8.06}
\newcommand{\primaryHTwoDf}{82}
\newcommand{\primaryHOneCohenD}{4.56}
\newcommand{\primaryHOneCohenDLo}{3.55}
\newcommand{\primaryHOneCohenDHi}{5.56}
\newcommand{\primaryHTwoCohenD}{1.58}
\newcommand{\primaryHTwoCohenDLo}{0.98}
\newcommand{\primaryHTwoCohenDHi}{2.16}
\newcommand{\primaryHOneWlsEst}{0.360}
\newcommand{\primaryHOneWlsLo}{0.325}
\newcommand{\primaryHOneWlsHi}{0.395}
\newcommand{\primaryHOneWlsP}{< .001}
\newcommand{\primaryHTwoWlsEst}{0.148}
\newcommand{\primaryHTwoWlsLo}{0.113}
\newcommand{\primaryHTwoWlsHi}{0.183}
\newcommand{\primaryHTwoWlsP}{< .001}
\newcommand{\primaryNGamesHThreeA}{60}
\newcommand{\primaryHThreeAEst}{-0.020}
\newcommand{\primaryHThreeALo}{-0.065}
\newcommand{\primaryHThreeAHi}{0.025}
\newcommand{\primaryHThreeAP}{.375}
\newcommand{\primaryHThreeAStat}{-0.89}
\newcommand{\primaryHThreeADf}{58}
\newcommand{\primaryHThreeACohenD}{-0.23}
\newcommand{\primaryHThreeACohenDLo}{-0.74}
\newcommand{\primaryHThreeACohenDHi}{0.28}
\newcommand{\primaryHThreeABF}{0.36}
\newcommand{\primaryHThreeAWlsEst}{-0.035}
\newcommand{\primaryHThreeAWlsLo}{-0.080}
\newcommand{\primaryHThreeAWlsHi}{0.010}
\newcommand{\primaryHThreeAWlsP}{.122}
\newcommand{\primaryHThreeBEst}{0.006}
\newcommand{\primaryHThreeBLo}{-0.005}
\newcommand{\primaryHThreeBHi}{0.017}
\newcommand{\primaryHThreeBP}{.304}
\newcommand{\primaryHThreeBStat}{1.03}
\newcommand{\primaryHThreeBDf}{174.1}
\newcommand{\primaryHThreeBBlockThreeEst}{0.007}
\newcommand{\primaryHThreeBBlockThreeLo}{-0.024}
\newcommand{\primaryHThreeBBlockThreeHi}{0.037}
\newcommand{\primaryHThreeBBlockThreeP}{.670}
\newcommand{\primaryHThreeBBlockThreeStat}{0.43}
\newcommand{\primaryHThreeBBlockThreeDf}{174.6}
\newcommand{\primaryHThreeCConcreteEst}{0.100}

\newcommand{\primaryHThreeCConcreteStat}{1.38}
\newcommand{\primaryHThreeCConcreteP}{.168}
\newcommand{\primaryHThreeCConcreteLo}{-0.042}
\newcommand{\primaryHThreeCConcreteHi}{0.242}

\newcommand{\primaryHThreeCUniqueEst}{-0.079}

\newcommand{\primaryHThreeCUniqueStat}{-0.63}
\newcommand{\primaryHThreeCUniqueP}{.531}
\newcommand{\primaryHThreeCUniqueLo}{-0.327}
\newcommand{\primaryHThreeCUniqueHi}{0.168}

\newcommand{\primaryHThreeCFreqEst}{0.057}

\newcommand{\primaryHThreeCFreqStat}{1.36}
\newcommand{\primaryHThreeCFreqP}{.180}
\newcommand{\primaryHThreeCFreqDf}{57.0}
\newcommand{\primaryHThreeCFreqLo}{-0.027}
\newcommand{\primaryHThreeCFreqHi}{0.141}
\newcommand{\primaryHFourAEst}{1.222}
\newcommand{\primaryHFourALo}{0.964}
\newcommand{\primaryHFourAHi}{1.547}
\newcommand{\primaryHFourAP}{.097}
\newcommand{\primaryHFourAStat}{1.66}
\newcommand{\primaryHFourABF}{0.28}
\newcommand{\primaryHFourBEst}{1.072}
\newcommand{\primaryHFourBLo}{0.862}
\newcommand{\primaryHFourBHi}{1.332}
\newcommand{\primaryHFourBP}{.534}
\newcommand{\primaryHFourBStat}{0.62}
\newcommand{\primaryHFourBBF}{0.084}
\newcommand{\primaryNSocialOpportunities}{10{,}885}

\newcommand{\primarySocialHitRateSocialMixed}{0.844}
\newcommand{\primarySocialFalseAlarmRateSocialMixed}{0.123}

\newcommand{\primaryHOneJaccardEst}{0.423}
\newcommand{\primaryHOneJaccardLo}{0.377}
\newcommand{\primaryHOneJaccardHi}{0.469}
\newcommand{\primaryHOneJaccardP}{< .001}
\newcommand{\primaryHTwoJaccardEst}{0.137}
\newcommand{\primaryHTwoJaccardLo}{0.092}
\newcommand{\primaryHTwoJaccardHi}{0.182}
\newcommand{\primaryHTwoJaccardP}{< .001}
\newcommand{\primaryHThreeAJaccardEst}{-0.003}
\newcommand{\primaryHThreeAJaccardLo}{-0.056}
\newcommand{\primaryHThreeAJaccardHi}{0.049}
\newcommand{\primaryHThreeAJaccardP}{.899}
\newcommand{\primaryHThreeBJaccardEst}{0.008}
\newcommand{\primaryHThreeBJaccardLo}{-0.005}
\newcommand{\primaryHThreeBJaccardHi}{0.022}
\newcommand{\primaryHThreeBJaccardP}{.234}
\newcommand{\primaryHThreeBBlockThreeJaccardEst}{0.002}
\newcommand{\primaryHThreeBBlockThreeJaccardLo}{-0.023}
\newcommand{\primaryHThreeBBlockThreeJaccardHi}{0.027}
\newcommand{\primaryHThreeBBlockThreeJaccardP}{.868}

\newcommand{\primaryNGamesThreeGroups}{65}
\newcommand{\primaryHOneThreeGroupsEst}{0.334}
\newcommand{\primaryHOneThreeGroupsLo}{0.299}
\newcommand{\primaryHOneThreeGroupsHi}{0.369}
\newcommand{\primaryHOneThreeGroupsP}{< .001}
\newcommand{\primaryHTwoThreeGroupsEst}{0.143}
\newcommand{\primaryHTwoThreeGroupsLo}{0.108}
\newcommand{\primaryHTwoThreeGroupsHi}{0.179}
\newcommand{\primaryHTwoThreeGroupsP}{< .001}
\newcommand{\primaryHFourAThreeGroupsEst}{1.132}
\newcommand{\primaryHFourAThreeGroupsLo}{0.903}
\newcommand{\primaryHFourAThreeGroupsHi}{1.419}
\newcommand{\primaryHFourAThreeGroupsP}{.282}
\newcommand{\primaryHFourBThreeGroupsEst}{0.928}
\newcommand{\primaryHFourBThreeGroupsLo}{0.724}
\newcommand{\primaryHFourBThreeGroupsHi}{1.190}
\newcommand{\primaryHFourBThreeGroupsP}{.557}
\newcommand{\primaryHOneActiveGroupsEst}{0.359}
\newcommand{\primaryHOneActiveGroupsLo}{0.324}
\newcommand{\primaryHOneActiveGroupsHi}{0.395}
\newcommand{\primaryHOneActiveGroupsP}{< .001}
\newcommand{\primaryHTwoActiveGroupsEst}{0.149}
\newcommand{\primaryHTwoActiveGroupsLo}{0.113}
\newcommand{\primaryHTwoActiveGroupsHi}{0.184}
\newcommand{\primaryHTwoActiveGroupsP}{< .001}
\newcommand{\primaryHFourAActiveGroupsEst}{1.187}
\newcommand{\primaryHFourAActiveGroupsLo}{0.941}
\newcommand{\primaryHFourAActiveGroupsHi}{1.498}
\newcommand{\primaryHFourAActiveGroupsP}{.147}
\newcommand{\primaryHFourBActiveGroupsEst}{1.079}
\newcommand{\primaryHFourBActiveGroupsLo}{0.867}
\newcommand{\primaryHFourBActiveGroupsHi}{1.343}
\newcommand{\primaryHFourBActiveGroupsP}{.497}
\newcommand{\primaryHOneTangramSetEst}{0.357}
\newcommand{\primaryHOneTangramSetLo}{0.321}
\newcommand{\primaryHOneTangramSetHi}{0.394}
\newcommand{\primaryHOneTangramSetP}{< .001}
\newcommand{\primaryHTwoTangramSetEst}{0.144}
\newcommand{\primaryHTwoTangramSetLo}{0.109}
\newcommand{\primaryHTwoTangramSetHi}{0.180}
\newcommand{\primaryHTwoTangramSetP}{< .001}
\newcommand{\primaryHFourATangramSetEst}{1.222}
\newcommand{\primaryHFourATangramSetLo}{0.966}
\newcommand{\primaryHFourATangramSetHi}{1.548}
\newcommand{\primaryHFourATangramSetP}{.095}
\newcommand{\primaryHFourBTangramSetEst}{1.072}
\newcommand{\primaryHFourBTangramSetLo}{0.863}
\newcommand{\primaryHFourBTangramSetHi}{1.332}
\newcommand{\primaryHFourBTangramSetP}{.531}
\newcommand{\primaryHOneLengthAdjustedEst}{0.344}
\newcommand{\primaryHOneLengthAdjustedLo}{0.307}
\newcommand{\primaryHOneLengthAdjustedHi}{0.382}
\newcommand{\primaryHOneLengthAdjustedP}{< .001}
\newcommand{\primaryHTwoLengthAdjustedEst}{0.149}
\newcommand{\primaryHTwoLengthAdjustedLo}{0.112}
\newcommand{\primaryHTwoLengthAdjustedHi}{0.186}
\newcommand{\primaryHTwoLengthAdjustedP}{< .001}
\newcommand{\primaryHFourALateDroppedEst}{1.230}
\newcommand{\primaryHFourALateDroppedLo}{0.971}
\newcommand{\primaryHFourALateDroppedHi}{1.559}
\newcommand{\primaryHFourALateDroppedP}{.086}
\newcommand{\primaryHFourBLateDroppedEst}{1.071}
\newcommand{\primaryHFourBLateDroppedLo}{0.861}
\newcommand{\primaryHFourBLateDroppedHi}{1.332}
\newcommand{\primaryHFourBLateDroppedP}{.537}

\newcommand{\secondarySemanticSepVsMixedEst}{0.007}
\newcommand{\secondarySemanticSepVsMixedLo}{-0.020}
\newcommand{\secondarySemanticSepVsMixedHi}{0.035}
\newcommand{\secondarySemanticSepVsMixedP}{.591}
\newcommand{\secondarySemanticSocialVsMixedEst}{0.081}
\newcommand{\secondarySemanticSocialVsMixedLo}{0.054}
\newcommand{\secondarySemanticSocialVsMixedHi}{0.108}
\newcommand{\secondarySemanticSocialVsMixedP}{< .001}
\newcommand{\secondaryAccSepVsMixedEst}{1.992}
\newcommand{\secondaryAccSepVsMixedLo}{1.683}
\newcommand{\secondaryAccSepVsMixedHi}{2.301}
\newcommand{\secondaryAccSepVsMixedP}{< .001}
\newcommand{\secondaryAccMixedVsSocialEst}{0.441}
\newcommand{\secondaryAccMixedVsSocialLo}{0.196}
\newcommand{\secondaryAccMixedVsSocialHi}{0.686}
\newcommand{\secondaryAccMixedVsSocialP}{< .001}
\newcommand{\secondaryAccSocialVsSocialFirstEst}{0.075}
\newcommand{\secondaryAccSocialVsSocialFirstLo}{-0.165}
\newcommand{\secondaryAccSocialVsSocialFirstHi}{0.314}
\newcommand{\secondaryAccSocialVsSocialFirstP}{.541}
\newcommand{\secondaryAccBlockEst}{0.253}

\newcommand{\secondaryAccBlockP}{< .001}
\newcommand{\secondaryAccBlockLo}{0.218}
\newcommand{\secondaryAccBlockHi}{0.288}
\newcommand{\secondaryIngroupListeners}{471}
\newcommand{\secondaryIngroupGames}{59}

\newcommand{\secondaryIngroupAmplifyEst}{0.023}
\newcommand{\secondaryIngroupAmplifyLo}{-0.025}
\newcommand{\secondaryIngroupAmplifyHi}{0.070}
\newcommand{\secondaryIngroupAmplifyP}{.341}

\newcommand{\secondaryGsSocialEst}{0.350}
\newcommand{\secondaryGsSocialLo}{0.091}
\newcommand{\secondaryGsSocialHi}{0.609}
\newcommand{\secondaryGsSocialP}{.009}
\newcommand{\secondaryGsSocialNGames}{59}
\newcommand{\secondaryGsSocialWlsEst}{0.184}
\newcommand{\secondaryGsSocialWlsLo}{-0.086}
\newcommand{\secondaryGsSocialWlsHi}{0.453}
\newcommand{\secondaryGsSocialWlsP}{.178}

\newcommand{\secondaryLengthBlockEst}{-0.068}

\newcommand{\secondaryLengthBlockP}{< .001}
\newcommand{\secondaryLengthBlockLo}{-0.076}
\newcommand{\secondaryLengthBlockHi}{-0.060}

\newcommand{\exploratoryPhaseOneGsReferSeparatedN}{30}
\newcommand{\exploratoryPhaseOneGsReferSeparatedMean}{0.378}
\newcommand{\exploratoryPhaseOneGsReferSeparatedSD}{0.111}
\newcommand{\exploratoryPhaseOneGsReferMixedN}{30}
\newcommand{\exploratoryPhaseOneGsReferMixedMean}{0.411}
\newcommand{\exploratoryPhaseOneGsReferMixedSD}{0.105}
\newcommand{\exploratoryPhaseOneGsSocialMixedN}{30}
\newcommand{\exploratoryPhaseOneGsSocialMixedMean}{0.388}
\newcommand{\exploratoryPhaseOneGsSocialMixedSD}{0.100}
\newcommand{\exploratoryPhaseOneGsSocialFirstN}{30}
\newcommand{\exploratoryPhaseOneGsSocialFirstMean}{0.368}
\newcommand{\exploratoryPhaseOneGsSocialFirstSD}{0.072}

\newcommand{\exploratoryPhaseTwoGsReferSeparatedN}{28}
\newcommand{\exploratoryPhaseTwoGsReferSeparatedMean}{0.555}
\newcommand{\exploratoryPhaseTwoGsReferSeparatedSD}{0.073}

\newcommand{\exploratoryGsChangeReferSeparatedMean}{0.172}
\newcommand{\exploratoryGsChangeReferSeparatedLo}{0.139}
\newcommand{\exploratoryGsChangeReferSeparatedHi}{0.206}

\newcommand{\exploratoryPhaseTwoGsReferMixedN}{28}
\newcommand{\exploratoryPhaseTwoGsReferMixedMean}{0.212}
\newcommand{\exploratoryPhaseTwoGsReferMixedSD}{0.077}

\newcommand{\exploratoryGsChangeReferMixedMean}{-0.209}
\newcommand{\exploratoryGsChangeReferMixedLo}{-0.247}
\newcommand{\exploratoryGsChangeReferMixedHi}{-0.172}

\newcommand{\exploratoryPhaseTwoGsSocialMixedN}{30}
\newcommand{\exploratoryPhaseTwoGsSocialMixedMean}{0.343}
\newcommand{\exploratoryPhaseTwoGsSocialMixedSD}{0.088}

\newcommand{\exploratoryGsChangeSocialMixedMean}{-0.045}
\newcommand{\exploratoryGsChangeSocialMixedLo}{-0.070}
\newcommand{\exploratoryGsChangeSocialMixedHi}{-0.022}

\newcommand{\exploratoryPhaseTwoGsSocialFirstN}{29}
\newcommand{\exploratoryPhaseTwoGsSocialFirstMean}{0.320}
\newcommand{\exploratoryPhaseTwoGsSocialFirstSD}{0.106}

\newcommand{\exploratoryGsChangeSocialFirstMean}{-0.049}
\newcommand{\exploratoryGsChangeSocialFirstLo}{-0.073}
\newcommand{\exploratoryGsChangeSocialFirstHi}{-0.027}

\newcommand{\exploratoryAccInGroupFirstBlockReferMixed}{0.915}
\newcommand{\exploratoryAccInGroupFirstBlockReferMixedLo}{0.894}
\newcommand{\exploratoryAccInGroupFirstBlockReferMixedHi}{0.937}
\newcommand{\exploratoryAccOutGroupFirstBlockReferMixed}{0.588}
\newcommand{\exploratoryAccOutGroupFirstBlockReferMixedLo}{0.546}
\newcommand{\exploratoryAccOutGroupFirstBlockReferMixedHi}{0.633}
\newcommand{\exploratoryAccInGroupLastBlockReferMixed}{0.963}
\newcommand{\exploratoryAccInGroupLastBlockReferMixedLo}{0.945}
\newcommand{\exploratoryAccInGroupLastBlockReferMixedHi}{0.979}
\newcommand{\exploratoryAccOutGroupLastBlockReferMixed}{0.864}
\newcommand{\exploratoryAccOutGroupLastBlockReferMixedLo}{0.831}
\newcommand{\exploratoryAccOutGroupLastBlockReferMixedHi}{0.899}

\newcommand{\exploratoryGsMeasuresR}{0.91}
\newcommand{\exploratoryGsMeasuresN}{235}

\newcommand{\surveyIdentificationMean}{6.28}
\newcommand{\surveyIdentificationSD}{1.08}

\newcommand{\surveyClosenessMean}{5.62}
\newcommand{\surveyClosenessSD}{1.44}

\newcommand{\surveyAgeN}{1008}
\newcommand{\surveyAgeMean}{39.98}
\newcommand{\surveyAgeSD}{11.90}
\newcommand{\surveyAgeMin}{18}
\newcommand{\surveyAgeMax}{81}
\newcommand{\surveyGenderN}{1008}
\newcommand{\surveyGenderFemale}{533}
\newcommand{\surveyGenderFemalePct}{52.9}
\newcommand{\surveyGenderMale}{455}
\newcommand{\surveyGenderMalePct}{45.1}
\newcommand{\surveyGenderNonBinary}{12}
\newcommand{\surveyGenderNonBinaryPct}{1.2}
\newcommand{\surveyGenderOther}{0}
\newcommand{\surveyGenderOtherPct}{0.0}
\newcommand{\surveyGenderNotSaid}{8}
\newcommand{\surveyGenderNotSaidPct}{0.8}
\newcommand{\surveyEducationN}{1006}
\newcommand{\surveyEducationLessThanHighSchool}{10}
\newcommand{\surveyEducationLessThanHighSchoolPct}{1.0}
\newcommand{\surveyEducationHighSchool}{114}
\newcommand{\surveyEducationHighSchoolPct}{11.3}
\newcommand{\surveyEducationSomeCollege}{246}
\newcommand{\surveyEducationSomeCollegePct}{24.5}
\newcommand{\surveyEducationBachelors}{465}
\newcommand{\surveyEducationBachelorsPct}{46.2}
\newcommand{\surveyEducationAdvancedDegree}{171}
\newcommand{\surveyEducationAdvancedDegreePct}{17.0}
\newcommand{\surveyFeltHumanN}{1008}
\newcommand{\surveyFeltHumanNo}{63}

\newcommand{\surveyNGamesFlagged}{49}

\makeatletter
\newcommand{\pval}[1]{\expandafter\pval@sign#1\@nil}
\def\pval@sign#1#2\@nil{p \ifx<#1<\else=#1\fi#2}
\makeatother

\newcounter{suppmethod}
\newcommand{\suppmethod}[2]{\refstepcounter{suppmethod}\subsection{Supplementary Methods \thesuppmethod: #1}\label{#2}}

\usepackage{titletoc}
\dottedcontents{subsection}[0pt]{\addvspace{0.5em}}{0pt}{0.8pc}
\dottedcontents{subsubsection}[1.5em]{\small}{0pt}{0.8pc}
\newcommand{\sitocentry}[1]{\addcontentsline{toc}{subsubsection}{\tablename~\thetable. #1}}

\begin{document}

\hypersetup{pageanchor=false}
\begin{titlepage}
\thispagestyle{empty}
\raggedright

{\bfseries\Large
\linespread{1.0}\selectfont
Communicative goals shape the survival of linguistic diversity under social contact
}

\vspace{1.0cm}

{\normalsize
Alicia M. Chen\textsuperscript{1}\!, Rebecca Saxe\textsuperscript{1}, and Robert D. Hawkins\textsuperscript{2}\par
}

\vspace{0.5cm}

{\normalsize
\textsuperscript{1} Department of Brain and Cognitive Sciences, MIT\par
\textsuperscript{2} Department of Linguistics, Stanford University\par
}

\vspace{1.0cm}

{\normalsize
Corresponding author:
Alicia M. Chen (\href{mailto:aliciach@mit.edu}{aliciach@mit.edu})\par
}

\vspace{0.3cm}

{\normalsize
Classification: Social Sciences (Psychological and Cognitive Sciences)\par
}

\vspace{0.3cm}

{\normalsize
\par
}

\vfill

\end{titlepage}
\hypersetup{pageanchor=true}

\setstretch{1.15}
\setlength{\emergencystretch}{3em}
\widowpenalty=10000
\clubpenalty=10000

\subsection*{Abstract}

When communities come into contact, their ways of speaking often become more similar. 
Yet sometimes, differences between groups persist. 
Why does this happen? 
These contrasting outcomes may reflect two basic motivations for using language: to be understood, and to express social identity. 
Yet how these motivations shape the trajectory of linguistic change remains unclear, because speakers' motivations are intertwined with patterns of social interaction in natural communities. 
Here we independently manipulated communicative goals and patterns of interaction in a large-scale, preregistered experiment (n = \overviewNPlayers{} participants across 120 nine-person populations). 
Groups of three first developed their own names for unfamiliar shapes while communicating only with one another. 
We then manipulated whether groups remained separate or mixed, and whether speakers were rewarded solely for being understood or also for being recognized as members of their original group. 
Even without explicit incentives to express social identity, groups developed distinct linguistic conventions that allowed listeners to identify group membership. 
When groups mixed, these differences rapidly diminished when speakers sought only to be understood. 
By contrast, the goal of expressing social identity helped sustain (but not amplify) existing differences, at a cost to communicative efficiency. 
Anticipating this social goal did not detectably alter the initial formation of conventions. 
Linguistic differences can thus emerge and acquire social meaning through ordinary efforts to communicate, and subsequently be sustained by speakers' motivations to express their social identity.

\vspace{0.2cm}

\subsection{Significance statement}
The way people speak often reveals which social groups they belong to. 
Here we study how linguistic differences come to serve as markers of social identity, and how this social function shapes their evolution. 
We experimentally show that distinct ways of speaking can emerge simply through people's efforts to understand one another. 
Once established, these differences provide a means of expressing social identity, giving people a reason to retain them even when adopting shared ways of speaking would facilitate communication across groups. 
Our findings reveal how linguistic differences that arise in the service of one function of language can subsequently be maintained in the service of another.

\newpage

\section{Main text}

One fundamental goal of using language is to refer to concepts or objects in the world \autocite{lewis1969convention,clark1996using,kemp2018semantic}. 
To communicate more effectively, people introduce new expressions and adopt those used by others, gradually developing shared linguistic conventions \autocite{clark1986referring,hawkins2023partners}. 
Consequently, people's ways of speaking tend to become more similar to those of the people they interact with \autocite{trudgill2004new,giles1991accommodation,pickering2004toward,kerswill2000creating}. 
Indeed, geographically or socially separated communities tend to use their own words -- from idiosyncratic expressions within households, friend groups, or workplaces, to regional variants (e.g., ``soda'' versus ``pop,'' or ``roundabout'' versus ``rotary'') \autocite{clark1996using,ananthasubramaniam2024networks}. 

When linguistic differences covary with community membership, the expressions people use convey information not only about what they are referring to, but also about the communities to which they belong \autocite{kinzler2021language,eckert2008variation,burnett2026social}. 
Linguistic differences that emerge through referential purposes can therefore provide a way to accomplish another communicative goal: signaling membership of a community, to other community members \autocite{chen2025signaling}. 
These two goals -- referring to the world, and signaling social identity -- can create competing pressures on linguistic choices. 
Expressions that are specific to one's community may be particularly effective for signaling group membership, but less effective for being understood by people outside the community \autocite{chen2025signaling,thurston1987processes}. 
Thus, the very linguistic differences that make it more challenging to communicate across communities, can also help speakers express their social identities. 
Such information about social identity can, in turn, be useful for evaluating who to trust, cooperate, and coordinate with \autocite{nettle1997social,roberts2010experimental,kinzler2021language,smaldino2022models,mcelreath2003shared}. 

The possibility of using linguistic differences to signal social identity raises the question of how their use for this purpose shapes the emergence and evolution of linguistic diversity. 
In the case of referential motivations, the consequences for linguistic diversity depend on patterns of social interaction: linguistic differences can emerge when communities interact separately, but may diminish when communities come into contact \autocite{trudgill1986dialects,livingstone2002evolution,centola2015spontaneous}.
The desire to signal social identity, however, may alter this relationship at different stages in the development of linguistic conventions.
During the initial formation of conventions, social-signaling motivations may lead speakers to develop more distinctive conventions than would emerge through separate interactions alone \autocite{nettle1997social,roberts2010experimental,roberts2013perspectives}.
When communities come into contact, social-signaling motivations may counteract pressures toward linguistic convergence, either by motivating speakers to retain existing group-specific conventions, or by motivating further differentiation \autocite{labov1963social,evans2019linguistic,epps2020amazonian,giles1991accommodation}.
Thus, the social function of linguistic differences may help explain their origins, their persistence, or both.

These possibilities speak to two longstanding questions in the study of language variation and change: the role of social identity in the emergence of distinct linguistic varieties \autocite{trudgill2008colonial,schneider2008accommodation,holmes2008contact,roberts2013perspectives}, and the conditions under which contact between communities leads to linguistic convergence or the maintenance of linguistic differences \autocite{hinskens2005study,evans2019linguistic,epps2020amazonian,graff2025patterns}. 
These complex population-level phenomena may have a common explanatory basis in the basic cognitive motivations for using language.
Here, we explore this possibility experimentally, examining how the emergence and evolution of linguistic diversity arise from the interplay between what individuals seek to accomplish through language and with whom they interact.

Identifying the contributions of these cognitive motivations is challenging because communicative motivations and patterns of social interaction are often intertwined in natural communities \autocite{roberts2010experimental,roberts2013perspectives}.
For instance, people who strongly identify with a community may interact disproportionately with other members of that community, making it difficult to determine whether their linguistic differences persist because speakers actively seek to signal their social identity or because they rarely encounter expressions used outside their community.
Moreover, the social, economic, and political forces that separate communities or bring them into contact may simultaneously alter speakers' motivations for their linguistic choices. 
For example, the growth of tourism on Martha's Vineyard not only increased contact with mainland speakers but may also have strengthened islanders' motivations to distinguish themselves linguistically \autocite{labov1963social}. 
Disentangling referential and social-signaling motivations therefore requires tracking linguistic conventions from their initial emergence through subsequent interactions, while experimentally separating patterns of social interaction from communicative motivations. 

To isolate these processes, we conduct a large, preregistered behavioral experiment (n = \overviewNPlayers{} participants producing \overviewNMessageWords{} words over \overviewNMessages{} messages), extending the classic repeated reference game paradigm \autocite{clark1986referring,hawkins2023partners,krauss1964changes} to nine-person experimental microsocieties. 
Each population is initially divided into three separate communities, whose members repeatedly interact by describing unfamiliar abstract shapes for their partners to identify. 
Importantly, by contrast to previous experiments \autocite{roberts2010experimental,sneller2018some,roberts2018social}, neither the linguistic conventions nor their social meanings are assigned in advance. 
Instead, these associations emerge through participants' histories of interaction, during which participants also develop a subjective sense of affiliation with their original communities. 
This allows us to investigate whether arbitrary linguistic differences that emerge through referential coordination can subsequently become markers of social identity, without the longstanding social identities and cultural histories that complicate inference in natural communities \autocite{tajfel1971social,efferson2008coevolution}.

We then manipulate whether participants continue interacting within their original communities or mix across group boundaries, and the relative importance of successful reference or signaling membership in their original communities. 
Comparing populations with the same referential goal but different interaction patterns allows us to isolate the effects of contact on linguistic convergence, while comparing populations with the same interaction patterns but different goals reveals how social-signaling motivations influence the maintenance or further differentiation of existing conventions. 
We also manipulate whether participants anticipate a future social-signaling goal, to investigate whether social-signaling motivations during the emergence of conventions influences their creation and influence. 
By tracking the emergence and evolution of conventions across multiple stages of the experiment, we can distinguish the processes that initially generate linguistic diversity from those that subsequently contribute to its maintenance or loss.

We find that conventions that initially emerge through referential coordination can subsequently become effective markers of group identity. 
When previously separated communities mix, referential goals promote convergence, whereas social-signaling motivations sustain much of this diversity at a cost to referential success, primarily by resisting further convergence rather than promoting further differentiation. 
Anticipating a future social-signaling goal has no detectable effect on the initial formation of conventions or their subsequent evolution. 
Together, these findings suggest that different cognitive motivations can be responsible for the emergence and persistence of linguistic diversity. 
The need to be understood can give rise to linguistic differences between communities, while the desire to express social identity can help sustain these differences when communities come into contact.

\begin{figure}[ht!]
    \centering
    \includegraphics[width=\textwidth]{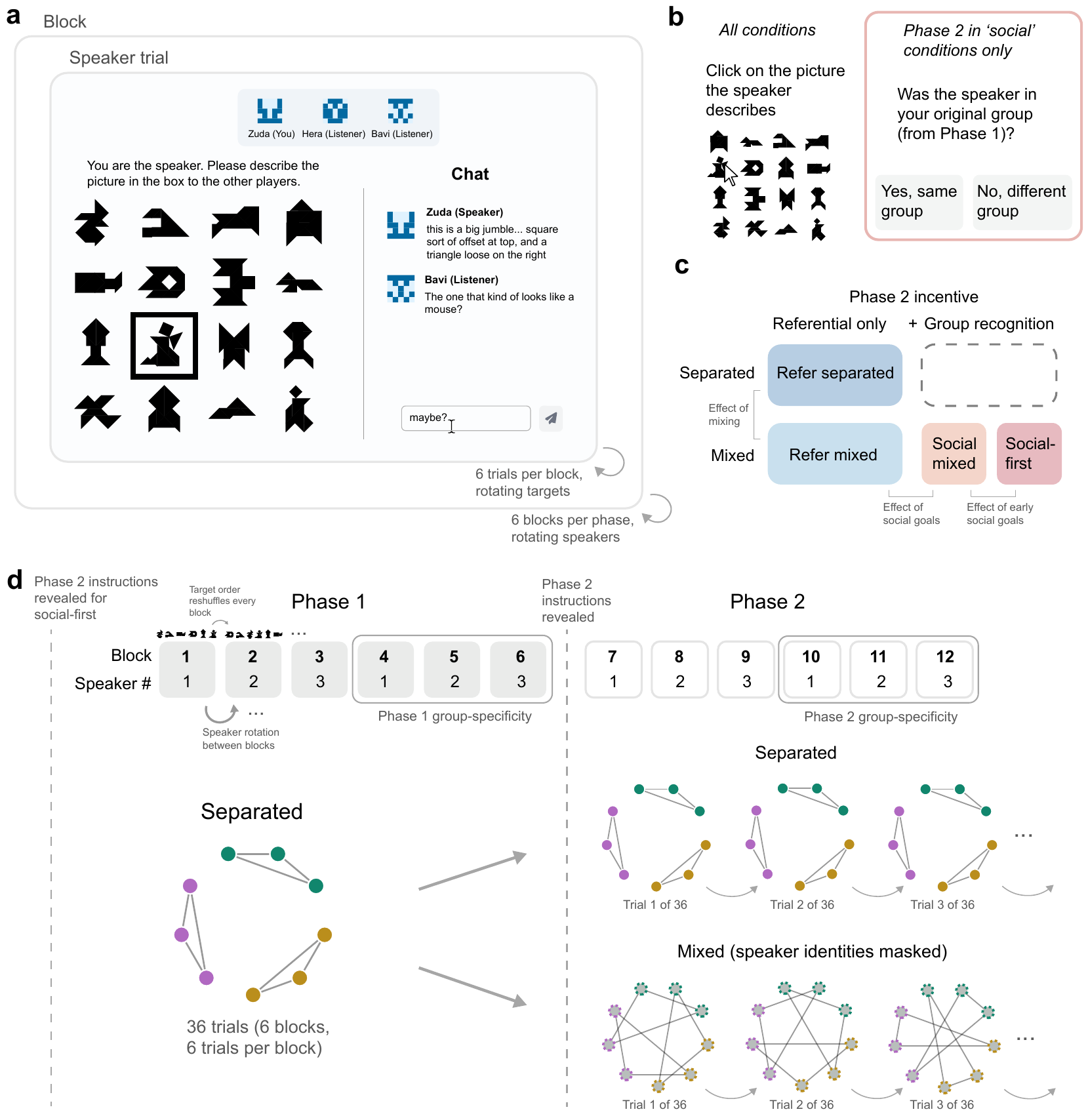}
    \caption{
        \textbf{Experimental design.}
\textbf{(a)} Example speaker screen. A speaker described six target tangrams in random order, one per trial, before the speaker role rotated for the next block. Two listeners could exchange chat messages with the speaker and selected the intended tangram from a grid of 16 shapes.
\textbf{(b)} Listener responses. All conditions rewarded correct reference; in Phase 2 of the social-mixed and social-first conditions, listeners also judged whether the speaker belonged to their original group.
\textbf{(c)} The four conditions varied social interaction patterns and incentives in Phase 2. The social-first condition previewed the social-signaling goal before Phase 1. 
\textbf{(d)} Each phase contained six blocks, with each participant speaking twice. Group specificity for each phase was computed using the final three blocks of the phase. The groups remained separate in refer-separated; in mixed conditions, partners were reshuffled each trial and identities were masked. 
    }
    \label{fig:experimental-design}
\end{figure}

\section{Results}

We recruited \overviewNPlayers{} fluent English players from the United States, who took part in an approximately one-hour-long, synchronous online communication game. 
The experimental procedures, analyses, stopping rules, and exclusion criteria were all preregistered prior to data collection (\url{https://osf.io/ut9b6/}).

We collected data from 120 nine-person `populations', with 30 populations assigned to each of four experimental conditions. 
Each population was initially divided into three separate groups of three participants, who repeatedly communicated about six unfamiliar tangrams (drawn from one of two stimulus sets; \autoref{fig:ed-tangrams}) presented among 16 possible referents. 
On each trial, one participant described a target tangram by typing messages into a chatbox, while two listeners attempted to identify the intended referent (\autoref{fig:experimental-design}a). 
The speaker described each of the six target tangrams in randomized order before the speaker role rotated to another participant. 
The experiment consisted of two phases of six blocks each (\autoref{fig:experimental-design}d). During Phase 1, participants communicated exclusively within their original groups, allowing each group to develop its own linguistic conventions for referring to the same shapes.

In Phase 2, we manipulated patterns of social interaction and communicative goals across four conditions (\autoref{fig:experimental-design}b-d). 
In the refer-separated condition, participants continued interacting within their original groups, with the goal of successful reference. 
In the refer-mixed condition, participants began interacting across group boundaries, with partners shuffled between trials and speaker identities masked, also with the goal of successful reference. 
In the social-mixed condition, participants experienced the same cross-group interactions but were additionally incentivized to signal their original group membership through their linguistic choices. 
In these games, listeners were asked both to identify the intended referent and to judge whether the speaker belonged to their original group, with most of the available points awarded for successful group recognition (\autoref{fig:experimental-design}b). 
Finally, the social-first condition was identical to the social-mixed condition, except that participants were informed about the future social-signaling goal before Phase 1.

A distinctive feature of our experimental approach is that it combines the richness of synchronous, natural-language social interaction with precise experimental control over the structure and motivations of communication. 
By observing repeated interactions among the same participants, we could trace the complete history of how linguistic conventions emerged and changed within each experimental population. 
For every interaction, we have precise information on not only what speakers said and who they communicated with, but also whether listeners successfully identified the intended referent and, in the social-signaling conditions, inferred the speaker's group membership. 
Thus, we could examine both how linguistic choices emerged and evolved under different communicative motivations, and how effectively those choices served referential and social-signaling functions. 
Unlike observational studies, in which patterns of social contact and communicative motivations are often intertwined, experimental approaches allow us to manipulate these factors independently while tracking their consequences over time \autocite{roberts2017linguist,scott2010language}. 

Our primary preregistered analysis focuses on population-level linguistic diversity in terms of semantic content. 
We quantified the semantic similarity of speakers' descriptions using sentence embeddings\footnote{Across all games, group-specificity using sentence embeddings was closely associated with group-specificity using a preregistered alternative measure based on word overlap (Pearson's $r = \exploratoryGsMeasuresR$ across \exploratoryGsMeasuresN{} end-of-phase estimates; \autoref{fig:ed-group-specificity}a).} and calculated a population-level measure of \textit{group-specificity}, capturing the extent to which descriptions of the same tangram were more similar within original groups than between groups (see Materials and Methods). 
This measure allowed us to trace how linguistic differences emerged and subsequently evolved under different patterns of interaction and communicative motivations.

Each preregistered hypothesis was tested as a planned contrast between two conditions in a regression model.
Because group-specificity is at the level of games, we tested hypotheses using regressions at the game level. 
The remaining outcomes were tested with mixed-effects regressions that account for repeated observations from the same populations, groups, participants, and tangrams (see Materials and Methods; the model formulas are in \autoref{tab:s-models} and the full results in \autoref{tab:s-tests}).
Throughout the Results, the tests of the primary hypotheses are labeled by their number (H1--H4, see Materials and Methods), and the secondary analyses are labeled as such. The remaining analyses are descriptive or exploratory, and explore how these outcomes came about. 

Despite the challenges associated with recruitment and attrition for synchronous online experiments \autocite{arechar2018conducting,boyce2024interaction}, \overviewNGamesComplete{} of the 120 populations completed the experiment with all nine participants intact (see \autoref{fig:ed-game-timelines}, \autoref{fig:ed-attrition-curves}; \autoref{tab:ed-attrition}).
Our primary analyses included all eligible games, with robustness analyses restricted to games that retained all three original groups based on our preregistered criteria (\autoref{tab:s-sensitivity}, \autoref{fig:ed-intact-games}). 

\subsection{Coordination under referential goals establishes group-specific conventions and social affiliation}

\begin{figure}[t!]
    \centering
    \includegraphics[width=\textwidth,height=0.62\textheight,keepaspectratio]{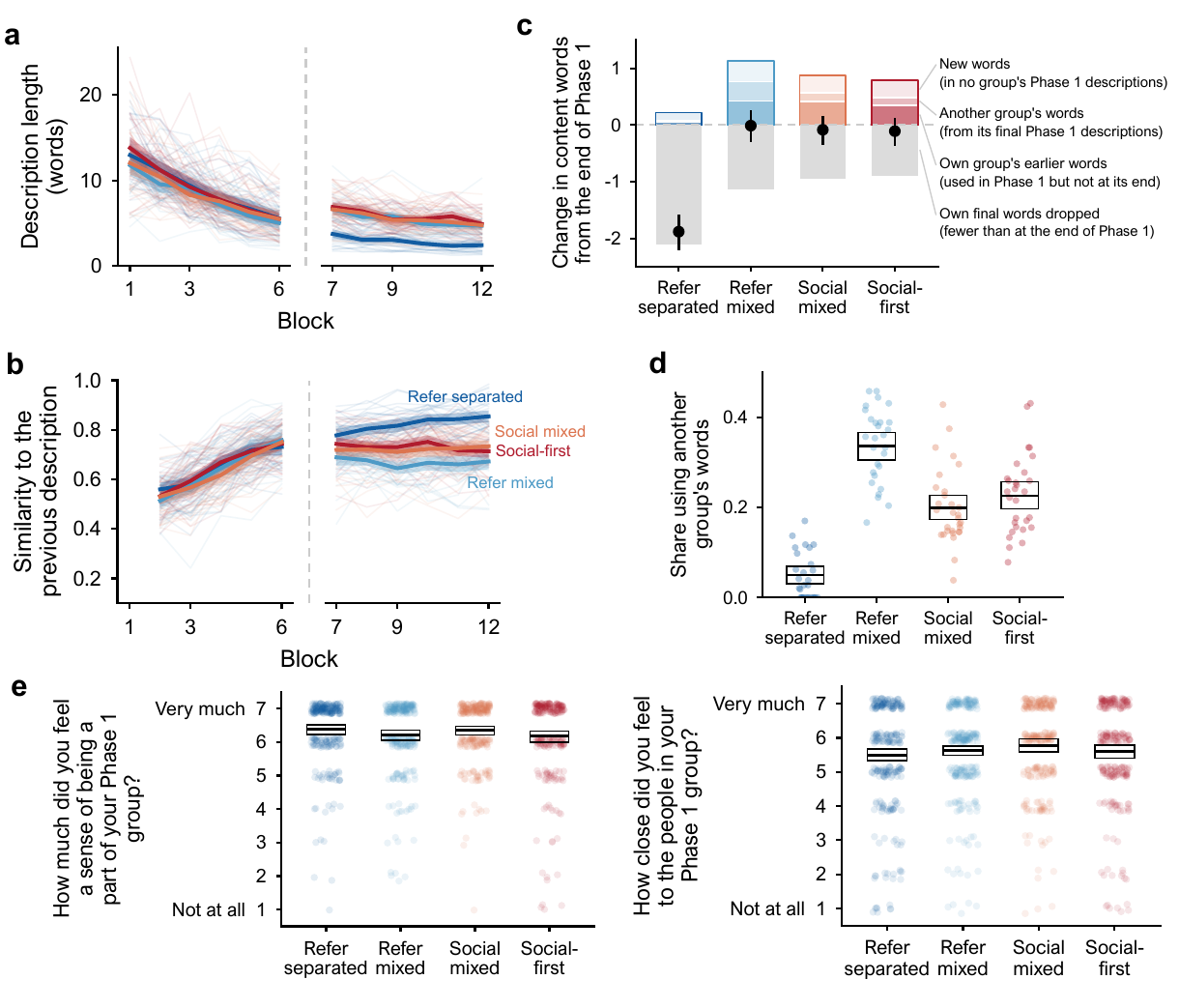}
    \caption{
        \textbf{Formation and use of group conventions.}
\textbf{(a)} Words per speaker description.
\textbf{(b)} Cosine similarity to the most recent preceding description of the same tangram by a member of the same original group.
\textbf{(c)} Mean change in distinct content words, from a speaker's final Phase 1 description to their Phase 2 descriptions of that tangram, broken down by type.
\textbf{(d)} Share of descriptions in the final three Phase 2 blocks using another group's words. Each point corresponds to one game. \textbf{(e)} Exit-survey ratings of feeling like being a part of a group, and closeness to other group members. Refer-separated participants were asked about ``your group'' rather than ``your Phase 1 group.''
In \textbf{(a,b)}, thin lines are game means and bold lines are pooled condition means; shading shows 95\% bootstrapped confidence intervals. In \textbf{(d,e)}, black lines are means and outlined boxes are 95\% bootstrapped confidence intervals. 
    }
    \label{fig:convention-formation}
\end{figure}

\begin{figure}[ht!]
    \centering
    \includegraphics[width=\textwidth,height=0.67\textheight,keepaspectratio]{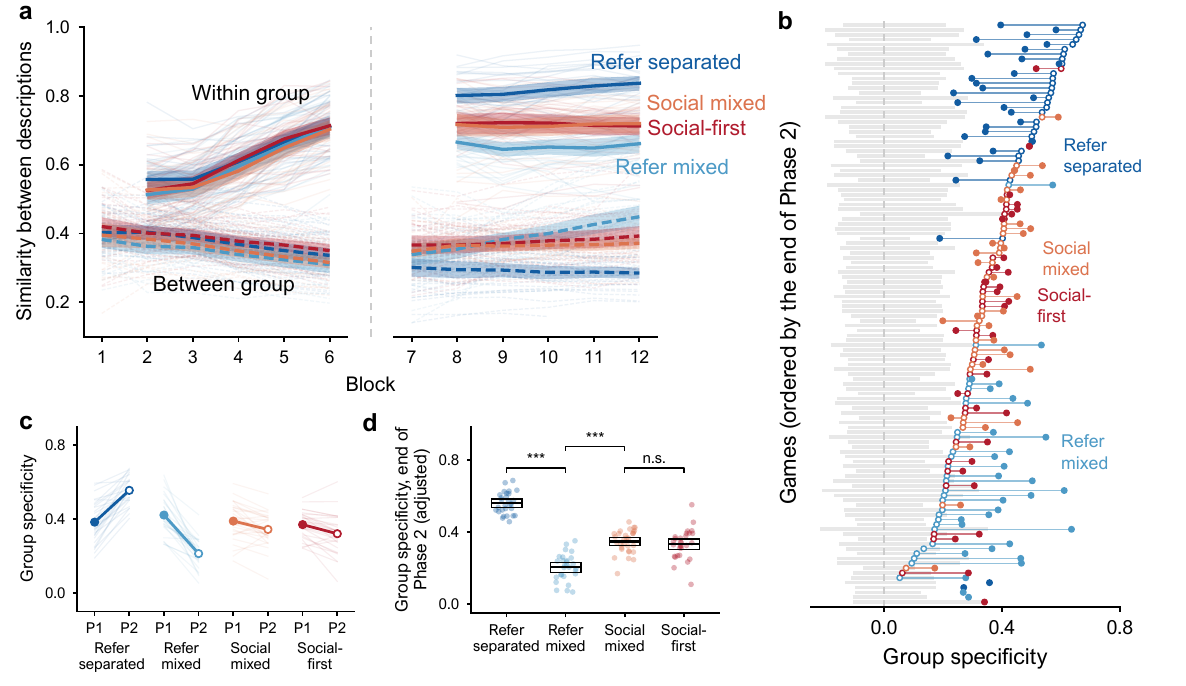}
    \caption{
        \textbf{Group-specificity under different patterns of contact and communicative goals.}
\textbf{(a)} Cosine similarity between descriptions of the same tangram from members of the same original group (solid) or different groups (dashed). Thin lines are game means; bold lines and shading are condition means and 95\% bootstrap intervals over games.
\textbf{(b)} Each row shows one game's group-specificity at the end of Phase 1 (filled point) and Phase 2 (open point), ordered by the Phase 2 value. Gray bars show the central 95\% of the game's Phase 1 permutation null distribution.
\textbf{(c)} Paired group-specificity endpoints for games with both estimates; thin lines show games and bold lines show condition means.
\textbf{(d)} Phase 2 group-specificity adjusted to a common Phase 1 value using the H1/H2 model's slope. Points are games, black lines are means, and outlined boxes are 95\% bootstrap intervals. 
Group-specificity is the within-group versus between-group coefficient (predicting pairwise similarity) from a per-game mixed-effects model. Endpoints use the final three blocks of each phase. Brackets show two-tailed tests, the preregistered contrasts H1 and H2 and an exploratory comparison of the two social conditions: $^{***}p < .001$; n.s., $p \geq .05$.
    }
    \label{fig:group-specificity}
\end{figure}

\begin{figure}[ht!]
    \centering
    \includegraphics[width=\textwidth,height=0.67\textheight,keepaspectratio]{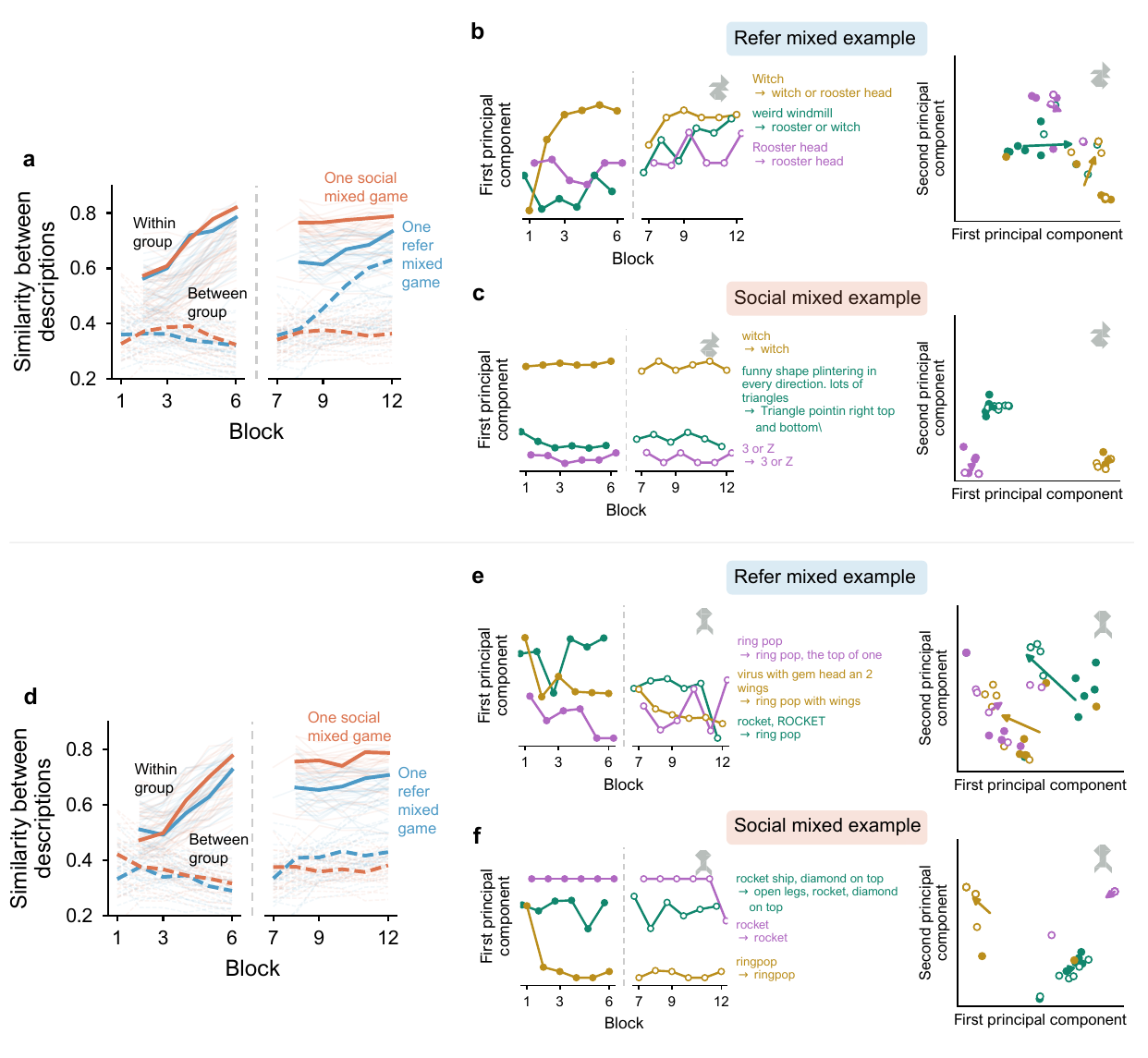}
    \caption{
        \textbf{Evolution of conventions in two pairs of example games.}
Each pair compares a refer-mixed and a social-mixed game matched on within- and between-group similarity during Phase 1. 
\textbf{(a,d)} Within-group (solid) and between-group (dashed) similarity over all six tangrams in the selected games, with other games in the two conditions shown as thin lines.
\textbf{(b,c,e,f)} Descriptions of the pictured tangram, colored by original group. Left plots show their first principal-component coordinate over blocks; right plots show the first two components. Each pair shares a projection fitted jointly to its two games' sentence embeddings. Filled points denote Phase 1 and open points Phase 2; arrows connect each group's phase centroids. 
    }
    \label{fig:examples}
\end{figure}

We first examined whether interactions within the initially separate groups produced both linguistic conventions and a sense of group affiliation. 
We focused on the three conditions with identical Phase 1 instructions and procedures (refer-separated, refer-mixed, and social-mixed), which follows the structure of multiparty reference games in prior work \autocite{boyce2024interaction}. 
We examine the fourth condition (social-first), in which participants anticipated a social-signaling goal from the outset, separately in a later section. 
To assess convention formation, we used preregistered mixed-effects regressions to estimate changes in each measure across blocks of Phase 1 (\autoref{tab:s-models}).

Consistent with previous research on convention formation in repeated reference games \autocite{hawkins2020characterizing,boyce2024interaction,krauss1964changes,clark1986referring}, participants developed increasingly efficient and stable ways of referring to the unfamiliar tangrams. 
Across conditions, descriptions became progressively shorter (i.e. efficient: change per block $= \checksLengthEst$ log words, 95\% CI $[\checksLengthLo, \checksLengthHi]$, $\pval{\checksLengthP}$) and increasingly similar to speakers' descriptions of the same tangram in previous blocks (i.e. stable: change per block $= \checksAdjacentEst$, 95\% CI $[\checksAdjacentLo, \checksAdjacentHi]$, $\pval{\checksAdjacentP}$; \autoref{fig:convention-formation}a-b).
At the same time, listeners' accuracy in identifying the intended referents increased to near-ceiling levels by the end of Phase 1 (odds ratio per block $= \checksAccuracyOR$, 95\% CI $[\checksAccuracyORLo, \checksAccuracyORHi]$, $\pval{\checksAccuracyP}$; \autoref{fig:out-group}c).
Thus, participants successfully established shared conventions that supported efficient referential communication within their initial groups of three. 

Importantly, these conventions differed across groups. Although all groups described the same tangrams, descriptions of the same referent became substantially more similar within groups and diverged between groups (\autoref{fig:group-specificity}a, \autoref{fig:ed-group-specificity}). 
By the end of Phase 1, nearly every population had therefore developed linguistic distinctions between groups \autocite{hawkins2020characterizing,boyce2024interaction,fay2010interactive} (\checksNGamesSigGSShared{} of \checksNGamesPermShared{} games exceeded a permutation baseline that shuffled the assignment of participants to groups, at $p < .05$; \autoref{fig:group-specificity}b).

Participants also developed a subjective sense of affiliation with their randomly assigned groups, even though they were strangers playing the game with others on the internet. In the exit survey, across conditions, participants reported feeling a sense of belonging to their original group ($M = \surveyIdentificationMean$, $\mathit{SD} = \surveyIdentificationSD$, on a seven-point scale) and closeness to its members ($M = \surveyClosenessMean$, $\mathit{SD} = \surveyClosenessSD$; \autoref{fig:convention-formation}e).
Some participants spontaneously described this affiliation in their open-ended responses. 
For example, participants remarked that they ``felt connected to my group like these were my people'' (social-mixed), ``It almost felt like an inside joke (but without the joke) and felt cool to be a part of something like that'' (refer-separated), ``I liked being able to recognize my original teammates in phase 2. It kind of made me feel like I was running into friends or familiar faces,'' (social-first), ``we felt kinship'' (social-first).
These responses suggest that even brief interactions among strangers in experimentally constructed communities can produce a sense of group affiliation \autocite{postmes2005social}, establishing a `social context' in which motivations to signal group membership could operate. 

Together, these findings establish that our experimental setting produced effective, group-specific linguistic conventions. 
Through generating these conventions, participants develoepd a sense of affiliation with their communities. 
We next examined how these conventions evolved when communities either remained separate, or began interacting across group boundaries.

\subsection{Cross-group contact promotes linguistic convergence}

\begin{figure}[t!]
    \centering
    \includegraphics[width=\textwidth,height=0.62\textheight,keepaspectratio]{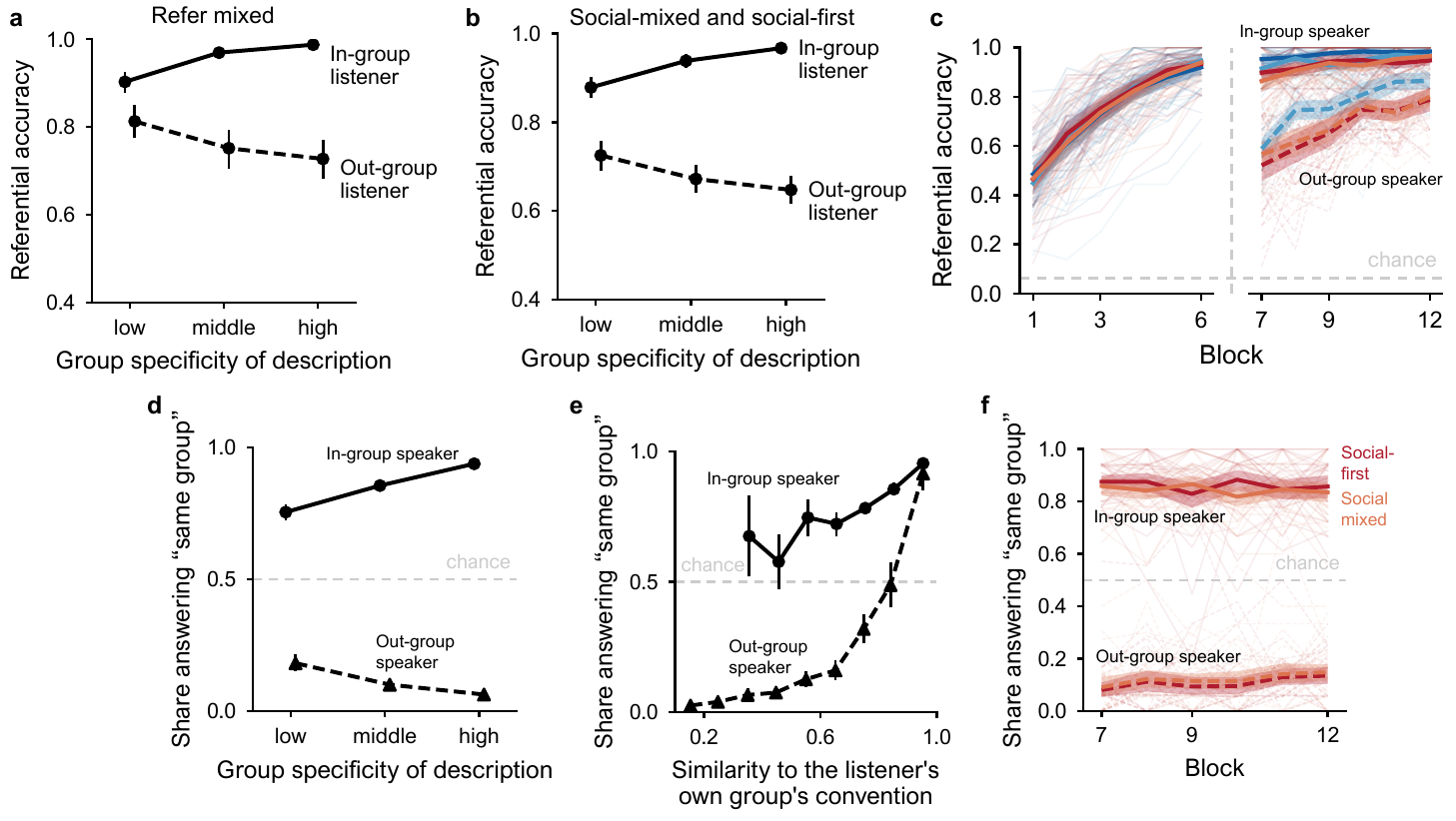}
    \caption{
        \textbf{Referential success and social recognition during cross-group interaction.}
\textbf{(a-b)} Phase 2 referential accuracy in the refer-mixed \textbf{(a)} and social conditions \textbf{(b)} pooled, by low, middle, and high thirds of the description's group-specificity (its similarity to the end-of-Phase-1 descriptions of the speaker's group minus its similarity to those of the other groups).
\textbf{(c)} Referential accuracy, separated by in-group (solid) and out-group (dashed) speakers.
\textbf{(d)} In the social conditions, share of group judgments answering ``same group,'' separated by in-group (solid) and out-group (dashed) speakers, by the same thirds of the description's group-specificity as in \textbf{(a-b)}.
\textbf{(e)} In the social conditions, share judgments answering ``same group,'' separated by actual in-group (solid) and out-group (dashed) speakers, based on similarity to the listener's own group conventions. Similarity was binned in increments of 0.1; bins with fewer than 30 judgments were omitted.
In-group descriptions with low similarity include misspelled or shortened forms of the group's own descriptions, and out-group descriptions with high similarity came mostly from groups that had independently arrived at the same description in Phase 1.
\textbf{(f)} In the social conditions, share of group judgments answering ``same group'' in each Phase 2 block, separated by in-group (solid) and out-group (dashed) speakers.
In \textbf{(c,f)}, thin lines show games and bold lines show pooled condition means. Shading and error bars are 95\% bootstrap intervals over games.
    }
    \label{fig:out-group}
\end{figure}

Our first preregistered hypothesis was that contact between previously separate communities would promote linguistic convergence. 
To test this, we compared the refer-separated and refer-mixed conditions, which differed in whether participants began interacting across group boundaries during Phase 2. 

When groups remained separate, their linguistic conventions continued to become more efficient and stable. Descriptions grew progressively shorter and increasingly similar to previous descriptions of the same tangrams (\autoref{fig:convention-formation}a-b). 
At the population level, group-specificity continued to increase throughout Phase 2 (mean change from the end of Phase 1 $= \exploratoryGsChangeReferSeparatedMean$, 95\% CI $[\exploratoryGsChangeReferSeparatedLo, \exploratoryGsChangeReferSeparatedHi]$; \autoref{tab:s-descriptives}, \autoref{fig:group-specificity}c).
By contrast, when groups began interacting with other groups, their conventions became less distinctive (mean change $= \exploratoryGsChangeReferMixedMean$, 95\% CI $[\exploratoryGsChangeReferMixedLo, \exploratoryGsChangeReferMixedHi]$).
The descriptions got and stayed longer than those in the separated condition, and speakers increasingly incorporated words that had previously been used by members of other groups (\autoref{fig:convention-formation}c-d). 

This process of lexical borrowing is illustrated by individual examples from the experiment (\autoref{fig:examples}; \autoref{fig:ed-example1}, \autoref{fig:ed-example2}).
In one refer-mixed population, the three groups initially referred to one example tangram as ``witch,'' ``rooster head,'' and ``weird windmill'' respectively.
After the groups began interacting, speakers increasingly combined these expressions, producing descriptions such as ``witch or rooster head'' (\autoref{fig:examples}b).
In another population, a group that started using ``rocket'' changed their expression to ``ring pop'', borrowing from another group (\autoref{fig:examples}e).
These examples illustrate how conventions that originated independently within separate communities became shared with other communities, through cross-group interaction.
At the population level, this led to a substantial reduction in linguistic diversity. 
As predicted and preregistered, group-specificity at the end of Phase 2 was  lower in refer-mixed than refer-separated populations, controlling for group-specificity at the end of Phase 1 (H1; adjusted difference, refer-separated minus refer-mixed $= \primaryHOneEst$, 95\% CI $[\primaryHOneLo, \primaryHOneHi]$, $t(\primaryHOneDf) = \primaryHOneStat$, $\pval{\primaryHOneP}$; \autoref{fig:group-specificity}c-d). 

What were the consequences of lost group-specificity for communication? 
When communities began interacting across group boundaries, at the beginning of Phase 2, listeners were initially substantially less accurate at identifying referents described by other groups than by members of their original groups (refer-mixed accuracy in the first block of Phase 2 $= \exploratoryAccOutGroupFirstBlockReferMixed$, 95\% CI $[\exploratoryAccOutGroupFirstBlockReferMixedLo, \exploratoryAccOutGroupFirstBlockReferMixedHi]$, with out-group speakers, against $\exploratoryAccInGroupFirstBlockReferMixed$, $[\exploratoryAccInGroupFirstBlockReferMixedLo, \exploratoryAccInGroupFirstBlockReferMixedHi]$, with in-group speakers; \autoref{fig:out-group}c).
However, accuracy for out-group speakers improved over successive blocks: by the end of Phase 2, out-group accuracy was close to in-group accuracy (out-group speakers: $\exploratoryAccOutGroupLastBlockReferMixed$, $[\exploratoryAccOutGroupLastBlockReferMixedLo, \exploratoryAccOutGroupLastBlockReferMixedHi]$, against in-group speakers: $\exploratoryAccInGroupLastBlockReferMixed$, $[\exploratoryAccInGroupLastBlockReferMixedLo, \exploratoryAccInGroupLastBlockReferMixedHi]$, in the final block).
Thus, the linguistic differences that had emerged through independent referential coordination created challenges for communication across group boundaries, although through mixing, people adopted and learned others' expressions and were able to eventually get better at communicating.

During mixing, what determined whether a particular utterance was successfully understood? 
Utterances that were more similar to the speaker's original group conventions, and less similar to those of the other groups, were more likely to be understood by in-group listeners but less likely to be understood by out-group listeners (\autoref{fig:out-group}a). 
Thus, the same linguistic conventions that facilitated communication within groups could hinder communication across groups.

Together, these findings show that linguistic differences arising from independent interactions within separate groups, are highly sensitive to subsequent patterns of social interaction. 
When groups remained separate, their conventions continued to diverge. 
When groups came into contact, linguistic diversity decreased, as the groups' conventions converged. 
Communicative success initially declined, but speakers rapidly adapted to the communicative demands of interacting across groups. 

\subsection{Social-signaling motivations preserve existing linguistic differences despite contact}

Our second preregistered hypothesis concerned whether motivations to signal social identity would counteract the convergence promoted by cross-group communication. 
To investigate these possibilities, we compared the refer-mixed and social-mixed conditions, in which participants experienced the same patterns of cross-group interaction but differed in their communicative goals.

Social-signaling motivations substantially altered the evolution of linguistic diversity. As preregistered, group-specificity at the end of Phase 2 was higher in social-mixed than refer-mixed populations, controlling for group-specificity at the end of Phase 1 (H2; adjusted difference, social-mixed minus refer-mixed $= \primaryHTwoEst$, 95\% CI $[\primaryHTwoLo, \primaryHTwoHi]$, $t(\primaryHTwoDf) = \primaryHTwoStat$, $\pval{\primaryHTwoP}$; \autoref{fig:group-specificity}c-d; \autoref{fig:hypothesis-tests}).
Ordering all the games by the group-specificity at the end of Phase 2, the refer-separated games tended to have the highest group-specificity, and the refer-mixed lowest, with the social conditions in between (\autoref{fig:group-specificity}b). 
Thus, despite having the same opportunities to encounter and adopt expressions from other groups, participants motivated to signal their social identity maintained more distinctive linguistic conventions. While group-specificity continued to increase when communities remained separate, and decreased substantially when they mixed under referential goals, it remained comparatively stable in the social-mixed condition (mean change $= \exploratoryGsChangeSocialMixedMean$, 95\% CI $[\exploratoryGsChangeSocialMixedLo, \exploratoryGsChangeSocialMixedHi]$; \autoref{fig:group-specificity}c).
Thus, social-signaling motivations appeared to primarily counteract convergence rather than drive additional differentiation. 
Speakers in the social-mixed condition adopted some words previously used by members of other groups, but did so less extensively than speakers in the refer-mixed condition (\autoref{fig:convention-formation}c-d) (see \autoref{fig:examples}, \autoref{fig:ed-example1}, and \autoref{fig:ed-example2} for examples). 
Their words at the end of Phase 2 were also more similar to their own final Phase 1 descriptions, suggesting they didn't change their language as much as in the refer-mixed condition (preregistered secondary analysis; difference in cosine similarity $= \secondarySemanticSocialVsMixedEst$, 95\% CI $[\secondarySemanticSocialVsMixedLo, \secondarySemanticSocialVsMixedHi]$, $\pval{\secondarySemanticSocialVsMixedP}$; \autoref{tab:s-secondary}).

These group-specific conventions were informative about speakers' social identities. In Phase 2 of the social-mixed condition, listeners were asked to judge whether speakers belonged to their original groups (\autoref{fig:experimental-design}b).
Listeners successfully distinguished in-group from out-group speakers, answering ``same group'' for a proportion of \primarySocialHitRateSocialMixed{} of in-group speakers and \primarySocialFalseAlarmRateSocialMixed{} of out-group speakers (preregistered secondary analysis; \autoref{fig:out-group}f; \autoref{fig:ed-other-results}b).
Moreover, listeners' judgments were systematically related to the linguistic conventions speakers used (\autoref{fig:out-group}d). The more closely a description resembled the listener's original group conventions, the more likely the listener was to judge the speaker as belonging to their group (\autoref{fig:out-group}e). 
This relationship was observed for both in-group and out-group speakers, suggesting that listeners used similarities to familiar linguistic conventions as cues to social identity \autocite{roberts2010experimental}. 
However, referential accuracy for out-group listeners was lower in the social-mixed condition than in the refer-mixed condition (\autoref{fig:out-group}c). 
Thus, the linguistic differences that allowed listeners to recognize speakers' group identities, were also associated with reduced communicative success \textit{across} groups (\autoref{fig:out-group}b,d).

Together, these findings suggest that linguistic conventions established through referential coordination can acquire a second function as markers of social identity. Motivations to signal this identity can, in turn, sustain differences between groups that might otherwise diminish through social contact, even at the expense of communicative success.

\subsection{No evidence that social-signaling goals accelerate the creation of linguistic diversity}

\begin{figure}[t!]
    \centering
    \includegraphics[width=0.8\textwidth]{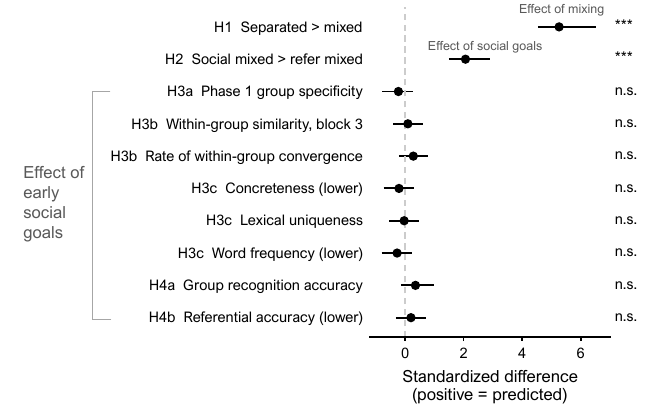}
    \caption{
        \textbf{Summary of the preregistered hypotheses.}
The points show standardized differences between conditions, with 95\% percentile-bootstrap intervals from resampling games within each condition. 
H1 and H2 use Phase 2 group-specificity adjusted for Phase 1; H3 and H4 compare social-first with social-mixed. H3b summarizes block-3 alignment and the linear rate of within-group similarity change over Phase 1 blocks 2-6. H3c summarizes final Phase 1 description properties; H4 summarizes Phase 2 accuracy. Significance marks come from the preregistered regression models: $^{***}p < .001$; n.s., $p \geq .05$.
    }
    \label{fig:hypothesis-tests}
\end{figure}

Finally, we investigated whether social-signaling motivations could also influence the initial emergence of linguistic differences. 
Although the preceding results suggested that social-signaling motivations counteracted convergence of expressions across communities, anticipating a future need to signal identity might also encourage the communities to develop more distinctive conventions from the outset. 
If so, social-signaling motivations could contribute to linguistic diversity not only by preserving existing differences, but also by shaping how those differences initially emerge.

To test this possibility, we compared the social-mixed and social-first conditions, which differed only in whether participants learned about the future social-signaling goal before Phase 1. 
We preregistered the predictions that, in populations that anticipated this goal, Phase 1 conventions would be more group-specific (H3a), would converge faster and be more closely aligned early in Phase 1 (H3b), and would be less concrete, more lexically distinctive, and lower in word frequency (H3c), and that in Phase 2 listeners would recognize speakers' group membership more accurately (H4a) but identify referents less accurately (H4b). There was no evidence for any of these hypotheses.

\begin{figure}[t!]
    \centering
    \includegraphics[width=\textwidth,height=0.67\textheight,keepaspectratio]{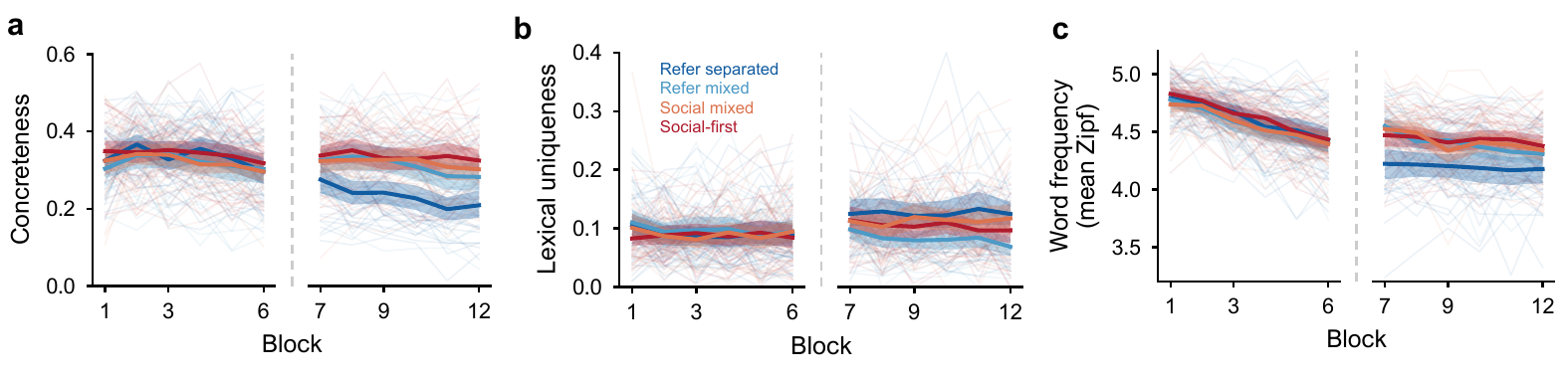}
    \caption{
        \textbf{Description properties across the experiment.}
\textbf{(a)} Concreteness: the proportion of content words matching a list of geometric, body-part, positional, and posture stems.
\textbf{(b)} Lexical uniqueness: the proportion of content-word tokens absent from every other original group's descriptions of the same tangram, pooling comparison descriptions across games and conditions within the same phase.
\textbf{(c)} Mean Zipf frequency of content words; higher values indicate more frequent vocabulary.
Thin lines show game means; bold lines and shading show pooled condition means and 95\% bootstrap intervals over games. 
    }
    \label{fig:description-properties}
\end{figure}

We first examined whether anticipating the social-signaling task encouraged groups to develop more distinctive conventions. We found no significant difference in group-specificity at the end of Phase 1 between the social-mixed and social-first conditions in our primary analysis (H3a; difference, social-first minus social-mixed $= \primaryHThreeAEst$, 95\% CI $[\primaryHThreeALo, \primaryHThreeAHi]$, $t(\primaryHThreeADf) = \primaryHThreeAStat$, $\pval{\primaryHThreeAP}$; \autoref{fig:hypothesis-tests}, \autoref{fig:ed-hypothesis-tests}). 
We also found no significant differences in within-group similarity early in Phase 1 ($\pval{\primaryHThreeBBlockThreeP}$) or in the rate at which descriptions became more similar over successive interactions ($\pval{\primaryHThreeBP}$; H3b; \autoref{tab:s-tests}; \autoref{fig:hypothesis-tests}, \autoref{fig:ed-hypothesis-tests}). 
We also tested other linguistic properties of speakers' expressions: whether participants who anticipated a social-signaling goal developed expressions that were less concrete, more lexically distinctive, or used less-frequent words, potentially making their language more informative about group membership through any of these channels. 
We found no significant differences on any of these preregistered measures (H3c; concreteness, $\pval{\primaryHThreeCConcreteP}$; lexical uniqueness, $\pval{\primaryHThreeCUniqueP}$; word frequency, $\pval{\primaryHThreeCFreqP}$; \autoref{tab:s-tests}; \autoref{fig:hypothesis-tests}, \autoref{fig:ed-hypothesis-tests}, \autoref{fig:description-properties}).

Finally, we examined whether advance knowledge of the social goal affected the subsequent communicative effectiveness of the resulting conventions. 
There were no significant differences between the social-mixed and social-first conditions in listeners' ability to recognize speakers' original group membership (H4a; odds ratio, social-first relative to social-mixed $= \primaryHFourAEst$, 95\% CI $[\primaryHFourALo, \primaryHFourAHi]$, $\pval{\primaryHFourAP}$) or in referential accuracy (H4b; odds ratio, social-mixed relative to social-first $= \primaryHFourBEst$, 95\% CI $[\primaryHFourBLo, \primaryHFourBHi]$, $\pval{\primaryHFourBP}$; \autoref{fig:hypothesis-tests}). The two conditions also showed similar trajectories of group-specificity during Phase 2 (mean change $= \exploratoryGsChangeSocialMixedMean$ in social-mixed and $\exploratoryGsChangeSocialFirstMean$ in social-first; \autoref{fig:group-specificity}c-d).

Because a nonsignificant difference cannot by itself distinguish the absence of an effect from insufficient data, we computed Bayes factors for the three primary comparisons ($\mathrm{BF}_{10}$, where values below 1 favor no difference between conditions; \autoref{tab:s-tests}), as preregistered.
For Phase 1 group-specificity, the Bayes factor fell just short of the preregistered threshold for moderate evidence of no difference and was therefore inconclusive (H3a; $\mathrm{BF}_{10} = \primaryHThreeABF$).
For Phase 2, there was moderate evidence of no difference in social-identification accuracy (H4a; $\mathrm{BF}_{10} = \primaryHFourABF$) and strong evidence of no difference in referential accuracy (H4b; $\mathrm{BF}_{10} = \primaryHFourBBF$).
These comparisons remained nonsignificant in a preregistered robustness analysis restricted to populations that retained all three original groups (\autoref{tab:s-sensitivity}).
Overall, we found little evidence that advance knowledge of the social goal changed how conventions emerged or how effectively they subsequently supported successful reference and social recognition.

Together, these results suggest that the group-specific conventions developed through referential coordination were sufficient to support social signaling motivations in our task. 
Previewing social-signaling incentives at the outset did not lead to more distinct conventions that were better for social signaling.

\section{Discussion} 

We tracked how linguistic conventions emerge and evolve in experimental microsocieties, to investigate how patterns of social interaction and communicative motivations jointly shape the emergence and evolution of linguistic diversity. 
Our approach combines the richness of natural-language social interaction with experimental control over the structure and goals of communication. 
We found that, under referential goals, linguistic differences rapidly emerged between separately interacting communities but diminished when these communities came into contact. 
Social-signaling motivations sustained much of this diversity, primarily by counteracting convergence rather than promoting further differentiation. 
Anticipating a future social-signaling goal had no detectable effect on convention formation. 
Together, these findings suggest that distinct cognitive motivations can underlie the emergence and persistence of linguistic diversity.

In Phase 1, participants rapidly developed efficient referring expressions, replicating central findings from the literature on linguistic convention formation \autocite{krauss1964changes,clark1986referring,hawkins2020characterizing,boyce2024interaction}. These expressions exhibited two characteristic properties of linguistic conventions: stability, as interlocutors consistently used shared expressions, and arbitrariness, as different groups developed different expressions for the same referents \autocite{lewis1969convention,hawkins2020characterizing,boyce2024interaction}. 
At the population level, these processes generated systematic associations between linguistic forms and group membership. 
Moreover, participants developed a sense of affiliation with their respective communities, creating conditions under which referring expressions could convey information not only about their intended referents but also about the social identities of their users \autocite{tajfel1971social}.

When the separated communities were brought into contact, participants initially struggled to communicate \autocite{weber2003cultural}. 
However, even a brief period of cross-group interaction was sufficient to produce substantial linguistic convergence, consistent with patterns documented in natural communities \autocite{trudgill1986dialects,hinskens2005study,centola2015spontaneous}. Thus, the same processes of referential coordination that generate linguistic diversity when communities interact separately, can contribute to its disappearance when communities come into contact.

Social-signaling motivations, however, counteracted this tendency toward convergence. 
Participants retained linguistic differences that had originally emerged through referential coordination, despite the resulting costs to referential efficiency. Thus, linguistic features that might otherwise disappear under pressures for referential efficiency can be maintained because they serve a social function \autocite{roberts2018social,fedzechkina2023social}. 
By manipulating communicative motivations while holding patterns of interaction constant, we identify a cognitive mechanism that may help explain why linguistic differences persist in some communities despite extensive social contact \autocite{epps2020amazonian,evans2019linguistic}.

Although social-signaling motivations helped sustain linguistic differences, we found no evidence that anticipating a future social-signaling goal increased differentiation during convention formation. 
This finding speaks to a longstanding debate in sociolinguistics about the role of social motivations in the emergence of linguistic varieties. 
While observational and experimental work has emphasized the role of social identity in driving linguistic differentiation \autocite{labov1963social,roberts2013perspectives}, others have argued that what is more important for the emergence distinct linguistic varieties, is instead ordinary processes of linguistic accommodation without necessarily an active motivation to express a distinct social identity \autocite{trudgill2008colonial,labov2001principles,livingstone2002evolution}. 
Although our findings do not rule out a role for social motivations in linguistic differentiation, they establish that such motivations are not necessary for linguistic differences to emerge. Our findings suggest that linguistic differences can acquire social functions independently of the motivations that originally gave rise to them \autocite{silverstein2003indexical,efferson2008coevolution}.

More broadly, our findings connect local cognitive mechanisms underlying language use, with the cultural evolution of linguistic variation. 
Previous research has investigated the evolutionary dynamics through which linguistic variants spread or decline within populations. 
Some approaches focus on methods to distinguish random processes from systematic selection pressures in historical patterns of language change \autocite{newberry2017detecting}. 
Others use computational models and controlled experiments to investigate how variants are learned, transmitted, and selected over time \autocite{reali2010words,ventura2022drift,smith2017language,tamariz2014cultural,sneller2018some}. 
In our research, we address a complementary level of explanation, concerning cognitive motivations that inform \textit{why} individuals have preferences for particular variants. 
For example, `selection' pressures for particular variants could be due to a number of cognitive factors: its usefulness for successful communication, its association with a socially relevant trait or group, or some combination of these functions \autocite{boyd1988culture,blythe2012s,sneller2018some,roberts2018social}. 
By experimentally manipulating referential and social-signaling motivations alongside patterns of social contact, our study directly investigates how these basic individual-level motivations contribute to the emergence and maintenance of linguistic diversity. 

The limitations of our approach primarily concerned the simplifications we made in order to cleanly isolate the cognitive mechanisms. 
First, we experimentally assigned communicative goals to participants. 
In natural communities, communicative motivations are be shaped by both the immediate demands of an interaction, and broader sociocultural factors such as the relative prestige of different groups or the social consequences of expressing particular affiliations \autocite{bell1984language,giles1991accommodation,trudgill1972sex,smaldino2022covert,van2022strategic}. 
Importantly, these broader factors may simultaneously shape patterns of social interaction. 
For example, people may be more motivated both to seek out interactions with members of higher-prestige groups, and to use linguistic variants that signal affiliation with those groups \autocite{henrich2001evolution,labov1973sociolinguistic}.
By experimentally disentangling communicative goals from patterns of social interaction, our approach isolates two pathways through which the same sociocultural factors may influence linguistic diversity. 
An important direction for future research is to understand how broader sociocultural circumstances shape linguistic evolution through their effects on these more basic mechanisms.

Second, to isolate the population-level consequences of different communicative motivations, we assigned all participants within a population the same communicative goal. 
In natural communities, however, speakers may differ in the relative importance they assign to successful reference and social identity. 
How does such heterogeneity shape the evolution of linguistic diversity? 
For instance, could a minority of speakers with strong social-signaling motivations sustain group-specific conventions even when most speakers prioritize successful reference \autocite{centola2018tipping,labov2001principles}? 
The consequences of such heterogeneity may themselves depend on the structure of social interaction, given evidence that properties such as population size and network topology can shape the evolution of linguistic conventions \autocite{raviv2019larger,boyce2024interaction,centola2015spontaneous}. 
Future experiments could investigate how variation in communicative motivations within populations, together with variation in interaction structure, gives rise to different trajectories of linguistic evolution. 

Understanding the mechanisms underlying linguistic diversity may be particularly important in a world where people increasingly encounter linguistic conventions originating outside their own communities. 
Migration, digital communication, and, more recently, interactions with generative AI systems create new opportunities for linguistic influence across social boundaries \autocite{dodsworth2017migration,sourati2026shrinking,agarwal2025ai}. 
Yet increased exposure to other ways of speaking does not always result in the disappearance of linguistic differences \autocite{eisenstein2014diffusion,ananthasubramaniam2024networks}. 
Our findings suggest that the consequences of such exposure depend not only on the opportunities people have to learn and adopt new linguistic variants, but also on how they strategically communicate based on the communicative functions of existing variants. 

More broadly, our findings illustrate how cultural differences can emerge and persist in the service of distinct cognitive motivations. Linguistic differences that initially arise through individuals' efforts to coordinate with one another, can acquire social significance that subsequently shapes their evolution. 
By experimentally isolating these motivations and tracing their consequences across populations, our approach connects the cognitive mechanisms guiding individual linguistic choices to the collective dynamics of cultural change.

\newpage

\section{Materials and methods}

The experimental procedures, analyses, stopping rule, and exclusion criteria were preregistered on the Open Science Framework (\url{https://osf.io/ut9b6/}).

\subsection{Ethics and participants}

We recruited adult fluent English speakers from the United States through Prolific. 
The final sample comprised \overviewNPlayers{} participants in \overviewNGames{} nine-person populations (participant characteristics in \autoref{tab:s-demographics}).
Out of these games, \overviewNGamesRanToCompletion{} ran to completion and \overviewNGamesComplete{} retained all nine participants through the end of Phase 2. Counts by condition are reported in \autoref{tab:ed-attrition}. 
All procedures were approved by the MIT Committee for the Use of Humans as Experimental Subjects (protocol \#0602001639). Informed consent was obtained from all participants.

Because the game depended on synchronous participation, we used a two-stage recruiting process. 
Participants first completed a short form assessing their eligibility and availability at a scheduled time, for which they received \$0.30. 
Eligible participants were then invited to the study at the scheduled time. 
After completing the consent form, instructions, and a comprehension quiz, participants entered a waiting room, where they waited up to 10 minutes to be assigned to a game. 
Participants not assigned to a game received \$2 for their time. 
Because of technical constraints, we could collect a max of five or six games at once, so we mostly collected one or two conditions per session to maximize the number of recruited players that could find a game (each game required 9 players to start, and players that completed the intro steps could only be moved around from games of the same condition). 
Once the game started, participants were randomly assigned to their Phase 1 three-person groups. 

\subsection{Sample size and stopping rule}

The preregistered stopping rule was to recruit 20 complete nine-person games per condition, with all nine participants active through the end of Phase 2, or to reach 120 started games in total, whichever came first. 
We ended up reaching 120 started games first\footnote{Note that we actually started 122 games -- we replaced two of them because at least one participant in each had already played a full game in an earlier session, due to experimenter error in applying exclusion criteria for those sessions.}.

The sample size was determined using a power analysis based on existing data from a corpus of multi-party reference games \autocite{boyce2024interaction} (Experiment 2b; six-person full-feedback condition). We used the data to simulate hypothetical `games' to test the contrast between the `refer-mixed' and the `refer-separated' conditions (the largest expected effect in our design). We did this by (1) treating six-person games as-is and randomly partitioning groups to approximate a `mixed' condition, and (2) randomly pairing these partitions from different games to approximate the `separated' condition. The difference in group-specificity between these simulated conditions was Cohen's $d=2.42$. Because this is a `ceiling' effect -- our primary comparison between `refer-mixed' and `social-mixed' was expected to yield a smaller effect -- we calculated the sample size needed to detect 50\% of this effect at 95\% power at $\alpha = 0.05$, requiring 19 games per condition, which we rounded up to 20.

\subsection{Materials}

In each game, participants communicated about a set of 6 target tangrams (\autoref{fig:ed-tangrams}a). Each game used one of two tangram sets, balanced within each condition.
We manually selected tangrams with high Shape Naming Divergence (SND) -- a measure of label variability across describers -- from a large dataset \autocite{ji2022abstract}.
The tangrams were displayed in a 4$\times$4 grid of 16 items: 6 targets, 6 non-targets from the alternate set, and 4 permanent distractors.
To discourage spatial descriptions (e.g., ``the one on the top left''), the grid order was randomized across participants but fixed within each game.
This design -- high-SND tangrams in a 16-item context, so that the tangrams are difficult to identify but also can be arbitrarily named -- was intended to encourage the emergence of group-specific conventions and reduction in description length over rounds.

\subsection{Procedure and experimental conditions}

We built the experiment using Empirica, a React-based framework for real-time multiplayer tasks \autocite{almaatouq2021empirica}, with custom server-side logic for group reshuffling, dropout detection and recovery, and role reassignment to support nine-player synchronous interactions. 

Participants played a multiparty reference game where they typed freely in a chat box to communicate about abstract tangrams \autocite{boyce2024interaction}. 
Each `game' consisted of 9 participants who interacted in subgroups (`groups') of 3. 
Upon entering the game, participants were randomly assigned to a group. 
In each round, one player (the `speaker') described the target tangram in a communal chat, and the two other players (the `listeners') in the group each made a guess by selecting one tangram (\autoref{fig:experimental-design}a).
Listeners could not make a selection until the speaker's first message had arrived.
All players received feedback about listeners' guesses.

The task consisted of two phases. 
In the first phase of the task, participants started by interacting within their assigned groups for 6 blocks (\autoref{fig:experimental-design}d).
In each block, one speaker described each of the six target tangrams once. At the end of the block, the speaker role moved to the next participant, and the next block began. 
Thus, because there were 3 speakers in a group, each participant was in the speaker role twice in the first phase of the task. 
Listeners earned 2 points if they successfully guessed the target tangram, and speakers earned up to 2 points based on the proportion of listeners who correctly guessed the target tangram (to account for smaller group size due to potential dropout). 
The between-game experimental manipulations (\autoref{fig:experimental-design}c) determined subsequent interaction partners and participants' incentives (the instructions for each condition are in \autoref{tab:s-instructions}):

\begin{enumerate}
    \item In the `refer-separated' condition, participants stayed in their initially assigned groups throughout the game, and continued playing the game as before, for 6 more blocks. 
    \item In the `refer-mixed' condition, after the initial 6 blocks, participants' group assignments were randomly shuffled, and their identities were masked. Groups were reshuffled on every trial in Phase 2, so that participants interacted in a newly composed group each round (\autoref{fig:experimental-design}d).
    At each reshuffling, the assignment of participants to groups was randomized with a constraint ensuring that exactly one of the two listeners in each group was from the speaker's original Phase 1 group.
    Every participant appeared under the name ``Player'' with an avatar that changed on every trial, so that partners could not be followed from one trial to the next. 
    This constraint ensured that each three-person group contained a listener from the speaker's original group, which was necessary for the social-identification task in the `social-mixed' condition; applying the same constraint here kept interaction patterns identical across the two mixed conditions.
    \item In the `social-mixed' condition, the interaction patterns matched the `refer-mixed' condition, but with an additional social signaling incentive: on each trial, alongside their tangram selection, listeners also guessed whether the speaker was in their originally assigned Phase 1 group (\autoref{fig:experimental-design}b).
    Participants primarily earned bonuses for social signaling: in addition to the standard 2 points for reference, listeners were rewarded six points for a correct response, and speakers were rewarded up to six points for the proportion of in-group listeners who correctly identified the speaker as a member of their original group.
    In addition to the referential feedback, listeners saw whether their social guess was correct or incorrect, and speakers saw how many of their original-group listeners recognized them.
    \item In the three conditions above, participants learned about the Phase 2 manipulation only at the transition from Phase 1 to Phase 2. By contrast, in the `social-first' condition, participants were told before Phase 1 began that in Phase 2 they would be rewarded primarily based on whether members of their original group could identify them from their descriptions. The comprehension quiz included a question confirming that participants understood this. Phase 2 otherwise followed the same structure as the `social-mixed' condition.
\end{enumerate}

Across all conditions, participants played for a total of 12 blocks (6 blocks in Phase 1, 6 blocks in Phase 2; \autoref{fig:experimental-design}d). Participants had 45 seconds to select a tangram in Phase 1 and 25 seconds in Phase 2. The shorter time limit in Phase 2 reflected the expectation that established conventions require less deliberation and was also intended to induce a trade-off between goals, to limit exhaustive optimization of both goals at once.
Each selection stage was followed by a 15-second feedback stage, and a selection stage ended early once every player in the game had responded. The median time from the start of a game to its end, or to a participant's removal, was \overviewMinutesMedian{} minutes (10th to 90th percentile, \overviewMinutesLowerDecile{} to \overviewMinutesUpperDecile{}).

Participants received a base pay of \$12 for completing the task, with a bonus of up to approximately \$8 based on the number of points they earned. Each point was worth \$0.056 in the `refer-separated' and `refer-mixed' conditions and \$0.023 in the `social-mixed' and `social-first' conditions; the lower rate accounted for the additional scoring opportunities from social guessing, keeping maximum bonuses similar across conditions.
Participants received partial pay proportional to time spent and points earned if the game ended early for reasons outside their control (e.g., their Phase 1 partners dropped out), and participants removed for inactivity received base pay prorated to the time they spent but forfeited their bonus.

Our goal was to measure the balance of referential and social signaling goals in the production of referring expressions. 
Thus, participants were instructed that to receive their pay, they needed to restrict chat messages to tangram-related discussion and to avoid discussing other topics. 
This instruction was designed to prevent the use of alternative strategies such as explicitly discussing one's group identity or coming up with an unrelated `codeword' for social signaling. 

\subsection{Exclusions and dropout handling}

Participants were removed from the experiment in real time if they (1) failed to pass a comprehension quiz about the task instructions after three attempts, or (2) idled for 3 consecutive rounds.
A round counted as idle for a speaker who did not send a message, and for a listener who did not make a selection although the speaker had sent a message.
Additionally, at the end of Phase 1, groups where fewer than two-thirds of participants achieved at least two-thirds referential accuracy as listeners during the last three blocks were removed from the game and compensated for their time.

The post-hoc screening criteria included consistently sending inappropriate, adversarial, or task-irrelevant messages (determined through post-hoc manual inspection of chat logs). 
We also flagged participants whose descriptions lengthened over Phase 1 (mean word count in their last block as speaker exceeding that in their first block as speaker by more than 5 words), as well as participants in groups where member(s) indicated evidence of playing with bots in the post-game survey.
After manual inspection of the chat logs of the flagged participants and groups, we excluded \overviewNExcludedParticipants{} participants for automated assistance. Other flagged participants were retained: among the retained participants, \overviewNLengthFlagged{} met the lengthening criterion, and \surveyFeltHumanNo{} of the \surveyFeltHumanN{} who answered the survey question reported not feeling that they were playing with other humans (in \surveyNGamesFlagged{} games).

The post-hoc participant exclusions removed only directly affected data: the excluded participant's messages and responses, similarity comparisons involving their descriptions, and listener accuracy observations from trials for which they were the speaker. Other eligible observations from their partners were retained, so that sharing an original group or game with an excluded participant did not itself justify exclusion.
The excluded participants all belonged to groups removed at the Phase 1 accuracy screen, so their exclusion affected Phase 1 data only.

To avoid losing all data for a 9-person game when one player idled or disconnected, we implemented several dropout-handling rules.
When a participant was removed, speaker roles were reassigned as necessary.
If two members of a participant's initial group remained active, gameplay continued; if two group members dropped out, the remaining member was removed and compensated for their time. The game continued as long as at least two original groups each retained at least two active members. The same rule applied in Phase 2, in all conditions: a participant whose original group had fallen to a single active member was removed and compensated for their time, because a lone member had no within-group partners in the `refer-separated' condition and no in-group listener for the social-identification task in the mixed conditions.
After a removal in the mixed conditions, the Phase 2 group assignment was chosen to satisfy a number of constraints: a two-person group was formed only when another three-person group could not be formed, the number of three-person groups satisfying the listener constraint was maximized, and the single listener of a two-person group still came from the speaker's original group on about half of the trials.
In the collected games, all \overviewReshuffleNTrios{} three-person groups formed in Phase 2 of the mixed conditions satisfied the constraint, and \overviewReshuffleNPairs{} of the \overviewReshuffleNGroups{} groups formed were two-person groups.

Analysis inclusion depended on the observations required for each outcome rather than on eventual game completion. For example, a test of H3 included available Phase 1 data, including data from groups removed by the Phase 1 accuracy screen and from games that later terminated, subject to the stated participant exclusions and measurement requirements. 
Attrition and exclusions by condition are reported in \autoref{tab:ed-attrition}, \autoref{fig:ed-game-timelines} and \autoref{fig:ed-attrition-curves}.

\subsection{Post-test survey}

Participants who finished the game or whose groups were removed at the Phase~1 accuracy check were asked to complete a post-test survey including questions about (a) perceived group identification strength, (b) perceived closeness, (c) awareness of group-specific language, (d) strategy, and (e) a check for perceived bot use. The survey also asked whether participants understood the instructions and collected demographics (\autoref{tab:s-survey}; ratings in \autoref{fig:convention-formation}e).

\subsection{Descriptions and preprocessing}

Our primary dependent variable was the descriptions speakers produced for the target tangram. 
Following previous work analyzing semantic content in repeated reference games \autocite{hawkins2020characterizing,boyce2024interaction}, we concatenated speakers' messages within a trial in timestamp order, separating messages with a comma. Note that listener turns were not included, so this representation may omit context from questions to which speakers gave brief answers.

Before concatenation, we filtered out non-referential messages (e.g., ``thanks'', ``good job'') using an LLM-based classifier (Supplementary Methods~\ref{sm:classifier}), retaining messages containing information helpful for identifying the target. 
Trials in which every speaker message was classified as non-referential were treated as trials without an analyzable description and excluded from utterance-based analyses, as were trials with no speaker message. Their proportions by condition are reported in \autoref{tab:ed-attrition}.

To measure semantic content, we embedded descriptions using the SBERT \texttt{paraphrase-\allowbreak MiniLM-\allowbreak L12-\allowbreak v2} model \autocite{reimers-2019-sentence-bert}, which transforms each description into a 384-dimensional vector. Cosine similarity between these vectors measured semantic similarity. Adjacent-description similarity compared each description with the most recent preceding description of the same tangram by a member of the same original group (\autoref{fig:convention-formation}b). 

\subsection{Group-specificity}

Our primary dependent metric was \textbf{group-specificity}. If the emergent lexicons are differentiated based on original group assignment, then a description a participant uses for a given tangram should be more similar to descriptions produced by members of the same group, compared to descriptions produced by members of other groups. 
Thus, for each game, we computed pairwise cosine similarities between SBERT embeddings of the latest available utterance per speaker and tangram within the relevant time window. We fit a linear mixed-effects model predicting similarity from whether the two speakers belonged to the same original group (\texttt{same\_group}), with random intercepts for tangram and for the speaker-speaker pair. 
The coefficient for \texttt{same\_group} corresponds to the group-specificity score: a positive coefficient indicates that within-group descriptions are more similar than between-group descriptions.
We also extracted the standard error of this coefficient to report within-game uncertainty and to construct weights for precision-weighted robustness analyses. 
We computed this metric separately for the final three blocks of Phase 1 (baseline group-specificity after convention formation)
and the final three blocks of Phase 2 (primary outcome variable; \autoref{fig:experimental-design}d, \autoref{fig:group-specificity}c). Three blocks is the minimum needed for each participant to produce one expression for each tangram, providing a complete ``lexicon.''

Because this coefficient reflects the difference between within-group and between-group similarity, a positive value could arise from high within-group convergence, low between-group similarity, or both. To disambiguate these contributions, we also reported the within-group and between-group cosine similarities separately, and how they evolved over blocks (\autoref{fig:group-specificity}a), as well as their difference for each tangram (\autoref{fig:ed-tangrams}b). The similarities over blocks compare each speaker's most recent description of a tangram up to that block, starting again at the Phase 1--Phase 2 boundary.
As a robustness check, we repeated the group-specificity analyses using content-word Jaccard similarity: the number of distinct content words shared by two descriptions divided by the number in their union (\autoref{fig:ed-group-specificity}a). Pairs were omitted when either description had no content words, so conventions consisting only of digits or single letters are not represented in this measure.

\subsection{Description properties}

We measured concreteness, lexical uniqueness, and word frequency (\autoref{fig:description-properties}). To compute all three measures, we first extracted the content words by alphabetic sequences, removing standard English stopwords from the NLTK list \autocite{bird2009nltk} (e.g., \textit{and}, \textit{the}), and retaining only words longer than one character.

\begin{itemize}
    \item \textbf{Concreteness}: the proportion of content words in each description that match concrete term stems, using prefix matching with a keyword list adapted from \textcite{boyce2024interaction}. The list comprises four categories: geometric terms (e.g., \textit{triangle}, \textit{square}, \textit{diamond}, \textit{line}), body-part terms (e.g., \textit{arm}, \textit{head}, \textit{leg}, \textit{foot}), positional terms (e.g., \textit{left}, \textit{right}, \textit{top}, \textit{bottom}, \textit{side}), and posture terms (e.g., \textit{kick}, \textit{kneel}, \textit{stand}, \textit{sit}, \textit{lean}). Prefix matching allows stems like \textit{squar} to match both \textit{square} and \textit{squares}.
    \item \textbf{Lexical uniqueness}: the proportion of content-word tokens in a description that do not appear in any other original group's descriptions for the same tangram, across games. The comparison vocabulary pools all eligible descriptions from all four conditions in the same phase, so H3c evaluates final Phase 1 descriptions against other groups' vocabulary throughout Phase 1. 
    \item \textbf{Word frequency}: the mean Zipf frequency of content words in each description, computed using the \texttt{wordfreq} package \autocite{speer2022wordfreq}, which draws on a variety of contemporary corpora (Wikipedia, Google Books, movie subtitles). Zipf frequency is a logarithmic scale where common words score higher (e.g., ``the'' $\approx$ 7.7) and rare words score lower. 
\end{itemize}

\subsection{Listener outcomes}

Referential accuracy was the proportion of eligible listener response opportunities with a correct target selection. Social-signaling accuracy was the corresponding proportion with a correct judgment of whether the speaker belonged to the listener's original group (\autoref{fig:out-group}c,f).

For both accuracy outcomes, an eligible response opportunity required an active listener assigned to the relevant task on a played trial, with a speaker message available during the response period. The presence of a speaker message was assessed before filtering non-referential messages. Correct responses received by the server's scoring cutoff were coded as 1; incorrect responses, responses that arrived after the cutoff, and ordinary timeouts without a submitted response were coded as 0. Opportunity counts, on-time response rates, late arrivals, and accuracy among on-time submitted answers are reported by condition and phase in \autoref{tab:s-opportunities}.

\subsection{Statistical analyses}

We conducted our primary analyses with frequentist regression models in R, using the lme4 and lmerTest packages for standard mixed-effects models \autocite{bates2015package,kuznetsova2017lmertest}. 
We began with the preregistered random-effects structures (specified in \autoref{tab:s-models}). If a fit raised an error, a convergence warning, or a singularity warning, we first removed correlations between random effects, then removed random slopes, starting with the smallest variance component \autocite{barr2013random}.
For models with binary outcomes (e.g., trial-level accuracy), we used logistic mixed-effects models.

\paragraph{Convention-formation checks.}

These checks assessed the starting state needed to interpret H1 and H2 as convergence or preservation of established group-specific conventions. The `refer-separated', `refer-mixed', and `social-mixed' conditions have the same Phase 1 procedure, with their Phase 2 manipulations disclosed only afterward. We pooled these three conditions for the convention-formation checks below. The `social-first' condition is excluded from this pooled assessment because its manipulation precedes Phase 1. 
For these checks, we fit linear mixed-effects models to the three shared-Phase-1 conditions, predicting log description length, referential accuracy, and adjacent-description similarity from block number (\autoref{tab:s-models}; \autoref{fig:convention-formation}a,b, \autoref{fig:out-group}c).

We also tested whether group-specificity at the end of Phase 1 exceeded chance levels. We conducted a permutation test: For each game, we permuted the assignment of participants to groups 1000 times and recalculated the group-specificity metric. We compared the observed group-specificity to this null distribution to obtain a p-value for each game's group-specificity value (\autoref{fig:group-specificity}b).

\paragraph{Inference criteria.}

Our primary analyses tested four classes of hypotheses using planned directional contrasts. 
For all contrasts, we used two-tailed tests with $\alpha = 0.05$, to remain sensitive to unexpected effects in the opposite direction. Because these contrasts test distinct, theoretically motivated hypotheses rather than a family of exploratory comparisons, we did not apply correction for multiple comparisons. 

For nonsignificant planned contrasts of the primary hypotheses H1, H2, H3a, H4a, and H4b, we computed Bayes factors to evaluate the relative evidence for the specified null hypothesis (a zero effect for the planned contrast) versus the alternative hypothesis. We refit the relevant model in brms \autocite{burkner2017brms} and computed each Bayes factor as a Savage--Dickey density ratio.
Following standard recommendations in psychological research \autocite{schonbrodt2018bayes}, we standardized the estimates and used a $\text{Cauchy}\left(0, \frac{\sqrt{2}}{2}\right)$ prior directly on the standardized effect for each tested contrast under the alternative. For the logistic models (H4a and H4b), the scale of the prior was multiplied by $\pi/\sqrt{3}$. We ran four chains of 10,000 iterations (2,000 warmup) for H3a and of 6,000 iterations (2,000 warmup) for H4a and H4b. 
We interpreted $\mathrm{BF}_{10} > 10$ as strong evidence for the alternative, $3 < \mathrm{BF}_{10} \leq 10$ as moderate evidence for the alternative, $\mathrm{BF}_{10} < 0.1$ as strong evidence for the null, $0.1 \leq \mathrm{BF}_{10} < 1/3$ as moderate evidence for the null, and values between $1/3$ and $3$ as inconclusive evidence.

\paragraph{H1 and H2: effects of mixing and social signaling.}

H1 and H2 both concern the group-specificity of lexical systems at the end of the experiment. Because group-specificity is a game-level summary statistic extracted from a within-game model (see above), we tested these hypotheses using ordinary least-squares regression predicting Phase 2 group-specificity from condition, with Phase 1 group-specificity as a predictor to account for variation in the lexical systems participants formed before the manipulation (\autoref{tab:s-models}).
This model is restricted to the three conditions that share the same Phase 1 procedure (`refer-separated', `refer-mixed', and `social-mixed'). 
As a robustness check, we repeated the same contrasts using weighted least squares, with weights equal to the inverse variance of the Phase~2 group-specificity estimates ($1/\text{SE}^2$, where SE is the standard error of the \texttt{same\_group} coefficient). We note that Phase~1 group-specificity is also estimated with uncertainty and that treating it as an observed predictor does not account for that uncertainty. 

We tested two planned contrasts by comparing estimated marginal means (\autoref{fig:group-specificity}d; \autoref{fig:hypothesis-tests}, \autoref{fig:ed-hypothesis-tests}):

\begin{itemize}
    \item \textbf{H1 (Effect of mixing):} `refer-separated' $>$ `refer-mixed'.
    \item \textbf{H2 (Effect of social signaling):} `social-mixed' $>$ `refer-mixed'.
\end{itemize}

\paragraph{H3: effects of anticipating the social goal on Phase 1 conventions.}

H3 concerns whether anticipating social signaling shapes convention formation in Phase 1. We made separate predictions about group-specificity (H3a), the rate and early level of within-group alignment (H3b), and each of three description properties (H3c; \autoref{fig:hypothesis-tests}, \autoref{fig:ed-hypothesis-tests}):

\textbf{H3a (Group-specificity).} We predicted that Phase 1 conventions would be more group-specific in the `social-first' condition than in the `social-mixed' condition.
We fit an ordinary least-squares regression predicting final Phase 1 group-specificity from condition, restricted to these two conditions. As a robustness check, we repeated the contrast using inverse-variance weights from the Phase~1 group-specificity estimates.
We tested the directional contrast `social-first' $>$ `social-mixed'.

\textbf{H3b (Convergence rate and early alignment).} We predicted that within-group conventions would converge faster in the `social-first' condition, and that they would be more closely aligned by the end of the first speaker cycle (Phase 1 block 3). We averaged within-group pairwise cosine similarities within each group, tangram, and block and fit two separate mixed-effects models, both restricted to the two `social' conditions (\autoref{tab:s-models}). We report two directional contrasts (`social-first' $>$ `social-mixed') separately for each model.
One model compared average linear change over Phase 1 blocks 2--6, and the other compared early alignment using only block-3 observations, with one mean per group and tangram.

\textbf{H3c (Description properties).} We predicted that descriptions in the `social-first' condition would be less concrete and geometric, more lexically distinctive, and use lower-frequency vocabulary.
We compared each participant's last available Phase 1 description of each tangram; descriptions without content words did not contribute.
For each measure, we fit a mixed-effects model restricted to the two conditions (with logistic mixed-effects models for concreteness and lexical uniqueness; \autoref{tab:s-models}; \autoref{fig:description-properties}).

\paragraph{H4: consequences for Phase 2 communication.}

H4 tests whether anticipating later social-identification goals affects Phase 2 communicative success. 
We fit logistic mixed-effects models restricted to Phase 2 in the `social-mixed' and `social-first' conditions, predicting social and referential accuracy on each trial (\autoref{tab:s-models}; \autoref{fig:hypothesis-tests}, \autoref{fig:ed-hypothesis-tests}). We included block number as a predictor to account for adaptation over the course of Phase 2.

\textbf{H4a (Social-identification accuracy).} We predicted that participants in the `social-first' condition would be more accurate at identifying group members during Phase 2.
We tested the directional contrast `social-first' $>$ `social-mixed'.
(Note that social-identification accuracy includes both recognizing in-group speakers and correctly rejecting out-group speakers.)

\textbf{H4b (Referential accuracy).} We predicted that referential accuracy would be lower in the `social-first' condition.
We tested the directional contrast `social-mixed' $>$ `social-first'.

\paragraph{Secondary analyses and robustness checks.}

To quantify semantic change, we compared each participant's last Phase 1 and last Phase 2 descriptions of each tangram using cosine similarity. We modeled Phase 2 referential accuracy as a function of condition, block, and their interaction. We also examined Phase 2 description length and tracked the three description properties across blocks and conditions (\autoref{fig:convention-formation}a, \autoref{fig:description-properties}). In the social conditions, we computed each listener's in-group advantage as referential accuracy with in-group speakers minus accuracy with out-group speakers. We separately summarized the in-group hit rate, out-group false-alarm rate, and balanced social accuracy (the mean of the hit rate and correct-rejection rate; \autoref{fig:out-group}f, \autoref{fig:ed-other-results}b). The secondary models are specified in \autoref{tab:s-models-secondary}.

Preregistered sensitivity analyses restricted Phase 2 tests to games retaining all three original groups (\autoref{fig:ed-intact-games}), added an active-group covariate, and adjusted group-specificity for description length. Additional analyses adjusted for tangram set and excluded late answers from H4 rather than scoring them as incorrect (\autoref{tab:s-models-sensitivity}).
The results of every preregistered test, the sensitivity analyses, and the secondary analyses are reported in \autoref{tab:s-tests}, \autoref{tab:s-sensitivity}, \autoref{tab:s-sensitivity-phase-one}, and \autoref{tab:s-secondary}.

\subsection{Descriptive analyses of conventions}

To relate descriptions to established conventions, we represented each group's Phase 1 convention for a tangram by the normalized mean embedding of its members' final Phase 1 descriptions (\autoref{fig:out-group}e).
The group-specificity of a single Phase 2 description was its mean cosine similarity to the descriptions of the same tangram given by the other members of its speaker's group in the final three blocks of Phase 1, minus its mean similarity to those given by members of the other groups, the game-level contrast applied to one description (\autoref{fig:out-group}a,b,d).
These analyses were descriptive and not preregistered.

For the figures, we used two complementary word-based descriptions of convention change. 
First, a group's convention words were content words appearing in at least two members' final Phase 1 descriptions of a tangram, excluding words meeting the same criterion in another group in that game. 
A subsequent description used a `convention' if it contained any of those words (\autoref{fig:convention-formation}d, \autoref{fig:ed-other-results}c).
Second, to capture changes in wording, we stemmed content words and counted distinct stems in each description. 
A stem was assigned, in order, to the own group's final Phase 1 wording, its earlier Phase 1 wording, another group's final Phase 1 wording, or words unmatched to those vocabularies. 
We compared each Phase 2 description with the same speaker's final Phase 1 description of that tangram (\autoref{fig:convention-formation}c; \autoref{fig:ed-example1}, \autoref{fig:ed-example2}).

\printbibliography[title=References]

\newpage

\subsection{Code and data availability}

The code for the experiments and analyses, and the anonymized data, are available at \url{https://github.com/aliciamchen/tangram_dialects}. 

\section{Funding}

This research was supported by a grant from the Simons Foundation to the Simons Center for the Social Brain at MIT (award \#6951949 to R.S.), and by a Gemini Academic Program Award to R.D.H. A.M.C. was supported by a graduate fellowship from the K. Lisa Yang ICoN Center at MIT.

\section{AI disclosure}

AI tools [GPT-4 through GPT-6.2, Claude 3–5 series, Gemini 3–4 series, Grok 4 series, and Cursor (including Composer and integrated language models)] were used to assist with software development, editing the paper, and generating figure captions and SI. All AI-generated content was reviewed, verified, and edited by the authors, who take full responsibility for the final work. 

\section{Competing interests}
The authors declare no competing interests.

\clearpage
\section{Supplementary figures}

\setcounter{figure}{0}
\renewcommand{\thefigure}{S\arabic{figure}}
\renewcommand{\theHfigure}{S\arabic{figure}}
\setcounter{table}{0}
\renewcommand{\thetable}{S\arabic{table}}
\renewcommand{\theHtable}{S\arabic{table}}

\begin{table}[h]
\centering
\small
\caption{\textbf{Games, participants, and attrition by condition.} A game ran to completion if at least two original groups remained viable through the end. 
Excluded participants were removed post hoc from the relevant analyses. The final row gives proportions of speaker trials without an analyzable description, including trials with no message or only non-referential messages.}
\begin{tabular}{lcccc}
\toprule
 & Refer separated & Refer mixed & Social mixed & Social-first \\
\midrule
Started games & \overviewNGamesReferSeparated & \overviewNGamesReferMixed & \overviewNGamesSocialMixed & \overviewNGamesSocialFirst \\
Ran to completion & \overviewNGamesRanToCompletionReferSeparated & \overviewNGamesRanToCompletionReferMixed & \overviewNGamesRanToCompletionSocialMixed & \overviewNGamesRanToCompletionSocialFirst \\
Complete nine-player games & \overviewNGamesCompleteReferSeparated & \overviewNGamesCompleteReferMixed & \overviewNGamesCompleteSocialMixed & \overviewNGamesCompleteSocialFirst \\
Participants & \overviewNPlayersReferSeparated & \overviewNPlayersReferMixed & \overviewNPlayersSocialMixed & \overviewNPlayersSocialFirst \\
Removed early & \overviewNRemovedReferSeparated & \overviewNRemovedReferMixed & \overviewNRemovedSocialMixed & \overviewNRemovedSocialFirst \\
\quad of which through no fault of their own & \overviewNRemovedNoFaultReferSeparated & \overviewNRemovedNoFaultReferMixed & \overviewNRemovedNoFaultSocialMixed & \overviewNRemovedNoFaultSocialFirst \\
Groups lost & \overviewNGroupsLostReferSeparated & \overviewNGroupsLostReferMixed & \overviewNGroupsLostSocialMixed & \overviewNGroupsLostSocialFirst \\
Excluded participants & \overviewNExcludedParticipantsReferSeparated & \overviewNExcludedParticipantsReferMixed & \overviewNExcludedParticipantsSocialMixed & \overviewNExcludedParticipantsSocialFirst \\
Speaker trials without a description & \overviewPropNoDescriptionReferSeparated & \overviewPropNoDescriptionReferMixed & \overviewPropNoDescriptionSocialMixed & \overviewPropNoDescriptionSocialFirst \\
\bottomrule
\end{tabular}
\label{tab:ed-attrition}
\end{table}

\begin{figure}[htbp]
    \centering
    \includegraphics[width=\textwidth]{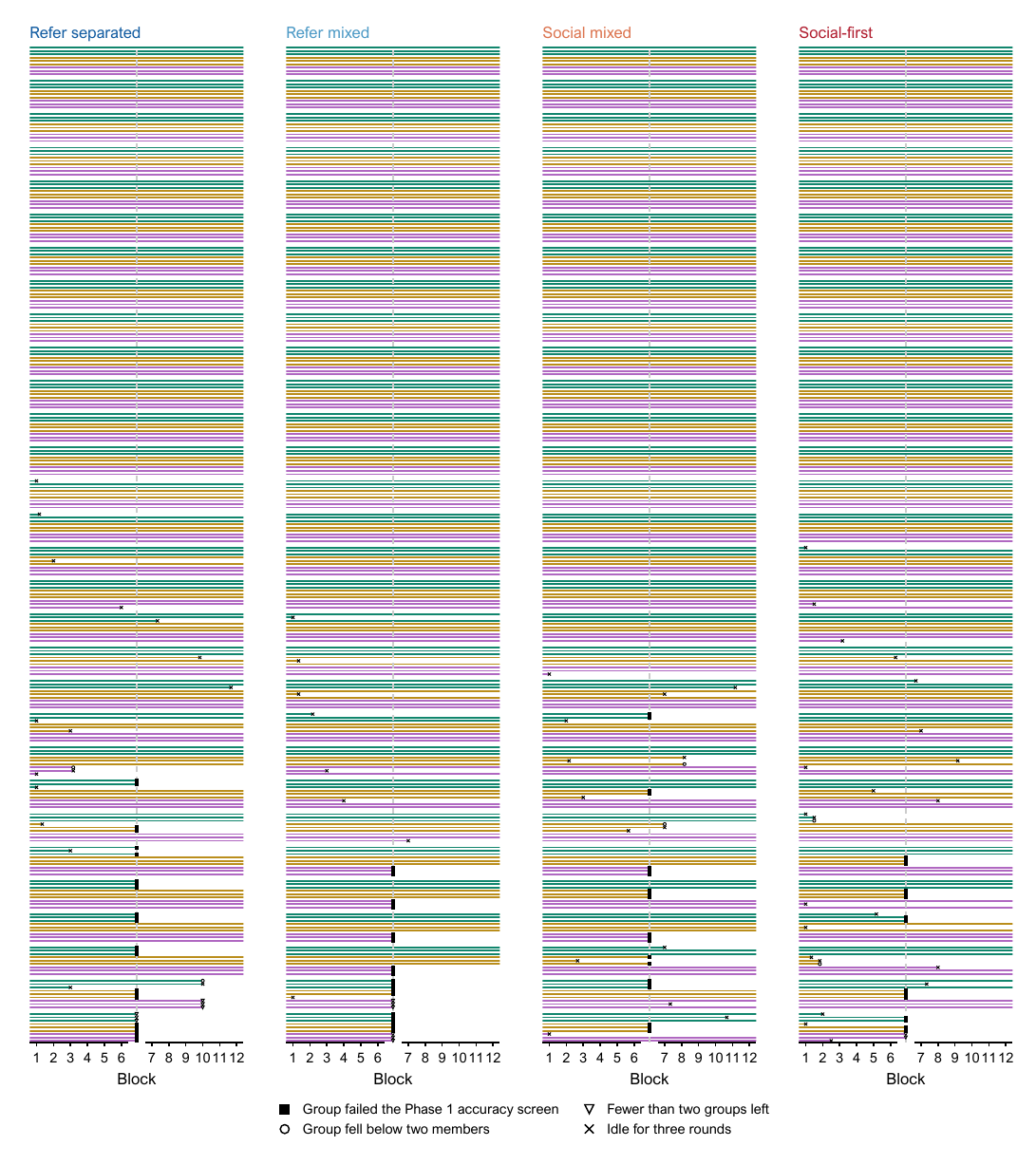}
    \caption{
        \textbf{Participation and removal throughout every game.}
Each column contains \overviewNGamesReferSeparated{} games in one condition. Each game has nine rows, one per participant, colored by original three-person group. A line ends when the participant was removed or the game ended. 
Symbols indicate the removal reason. 
The dashed vertical line marks the Phase 1 accuracy screen. 
Games are ordered with intact games first, followed by games that lost players but retained three groups, games that retained two groups, and games that ended early. 
    }
    \label{fig:ed-game-timelines}
\end{figure}

\begin{figure}[htbp]
    \centering
    \includegraphics[width=\textwidth,height=0.67\textheight,keepaspectratio]{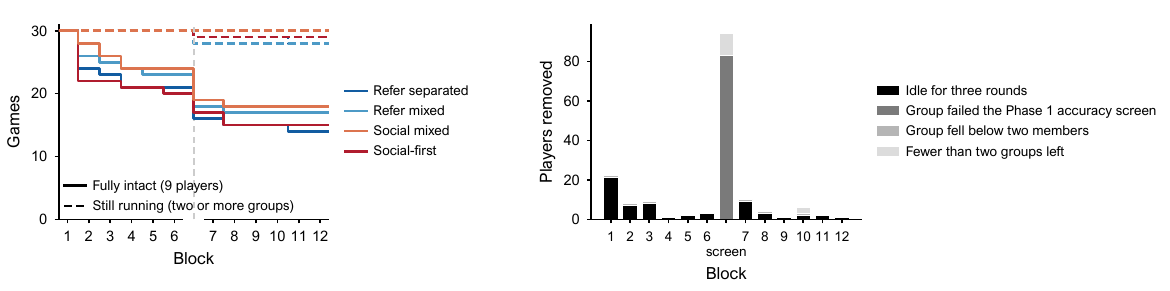}
    \caption{
        \textbf{Game retention and reasons for participant removal.}
Left, games retaining all nine participants (solid) and games still running with at least two viable original groups (dashed), by condition. Right, numbers of participants removed during each block, stacked by removal reason. Removals at the Phase 1 accuracy screen are shown separately between blocks 6 and 7. Of \overviewNGames{} started games, \overviewNGamesRanToCompletion{} ran to completion and \overviewNGamesComplete{} retained all nine participants.
    }
    \label{fig:ed-attrition-curves}
\end{figure}

\begin{figure}[htbp]
    \centering
    \includegraphics[width=\textwidth,height=0.67\textheight,keepaspectratio]{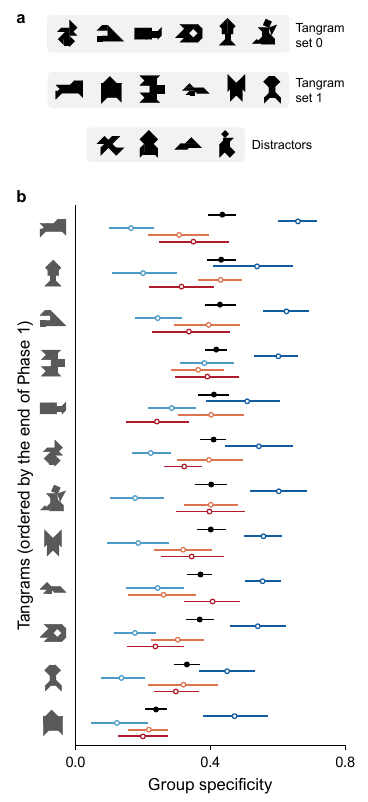}
    \caption{
        \textbf{Tangram stimuli and group-specificity by target.}
\textbf{(a)} The two sets of six targets and four permanent distractors. Each game used one of the two target sets. 
\textbf{(b)} Mean within-group minus mean between-group cosine similarity in the final three blocks of a phase, for each tangram. Filled black points pool Phase 1 observations across all four conditions, including social-first. 
Open points show Phase 2 separately for refer-separated (dark blue), refer-mixed (light blue), social-mixed (orange), and social-first (red). 
Bars are 95\% bootstrap intervals over games.
Tangrams are ordered by their Phase 1 value. Note that these target-level differences are descriptive; the primary per-game estimate pools tangrams in a mixed-effects model.
    }
    \label{fig:ed-tangrams}
\end{figure}

\begin{figure}[htbp]
    \centering
    \includegraphics[width=\textwidth,height=0.67\textheight,keepaspectratio]{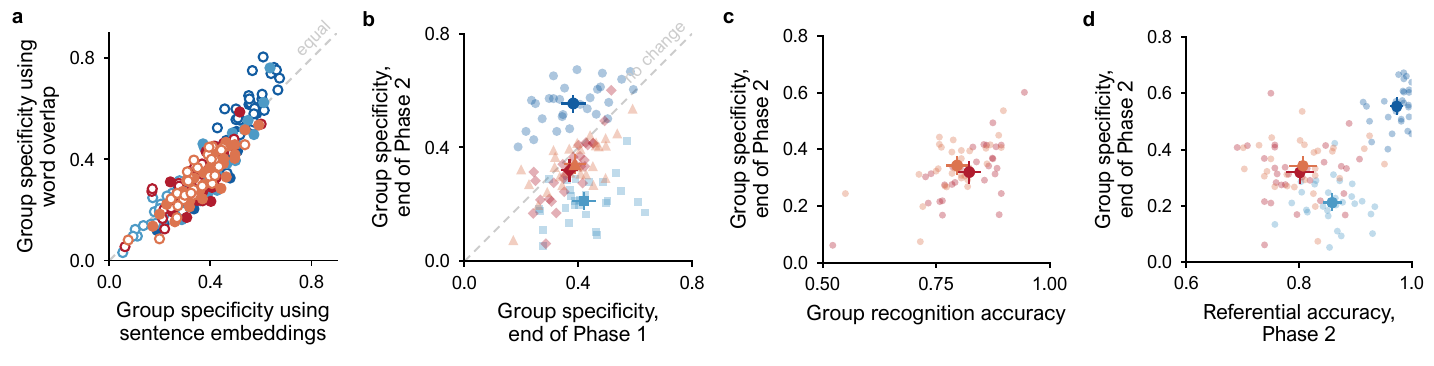}
    \caption{
        \textbf{Agreement between measures and associations with communicative success.}
\textbf{(a)} Per-game group-specificity based on sentence embeddings and content-word Jaccard overlap. Filled points show Phase 1 and open points Phase 2. 
\textbf{(b)} Phase 1 versus Phase 2 group-specificity for games with both endpoints; the dashed line marks no change.
\textbf{(c)} Phase 2 social-identification accuracy versus final group-specificity in the social conditions.
\textbf{(d)} Phase 2 referential accuracy versus final group-specificity in all conditions.
In \textbf{(b--d)}, small points are games and large points are condition means with horizontal and vertical 95\% bootstrap intervals over games. Colors identify refer-separated (dark blue), refer-mixed (light blue), social-mixed (orange), and social-first (red); squares and triangles additionally distinguish refer-mixed and social-mixed where shown. 
    }
    \label{fig:ed-group-specificity}
\end{figure}

\begin{figure}[htbp]
    \centering
    \includegraphics[width=\textwidth,height=0.67\textheight,keepaspectratio]{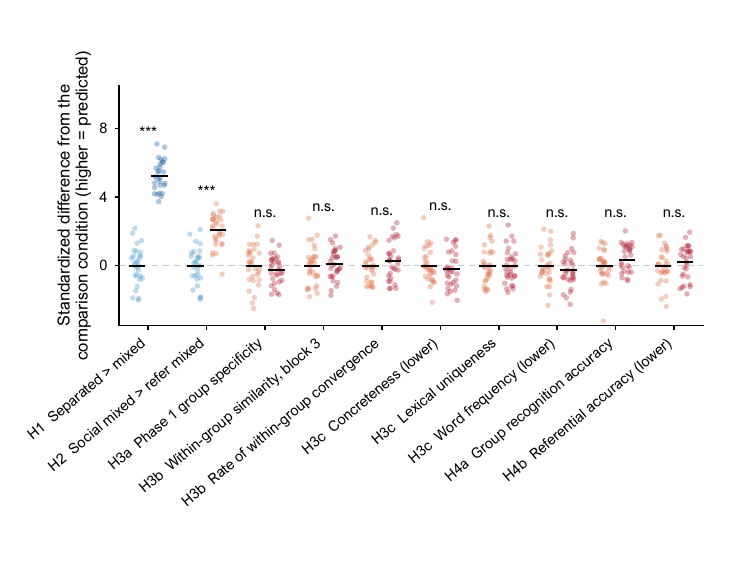}
    \caption{
        \textbf{Per-game values underlying the standardized hypothesis summary.}
Each pair of columns shows the comparison condition on the left and the condition predicted to differ on the right. Points are games; black lines are means. Values are centered on the comparison condition's mean, divided by the pooled within-condition standard deviation, and signed so that larger values match the prediction. H1 compares refer-separated with refer-mixed; H2 compares social-mixed with refer-mixed; H3 and H4 compare social-first with social-mixed. H1/H2 values are adjusted for Phase 1 group-specificity. Significance marks report the preregistered model tests: $^{***}p < .001$; n.s., $p \geq .05$.
    }
    \label{fig:ed-hypothesis-tests}
\end{figure}

\begin{figure}[htbp]
    \centering
    \includegraphics[width=\textwidth,height=0.62\textheight,keepaspectratio]{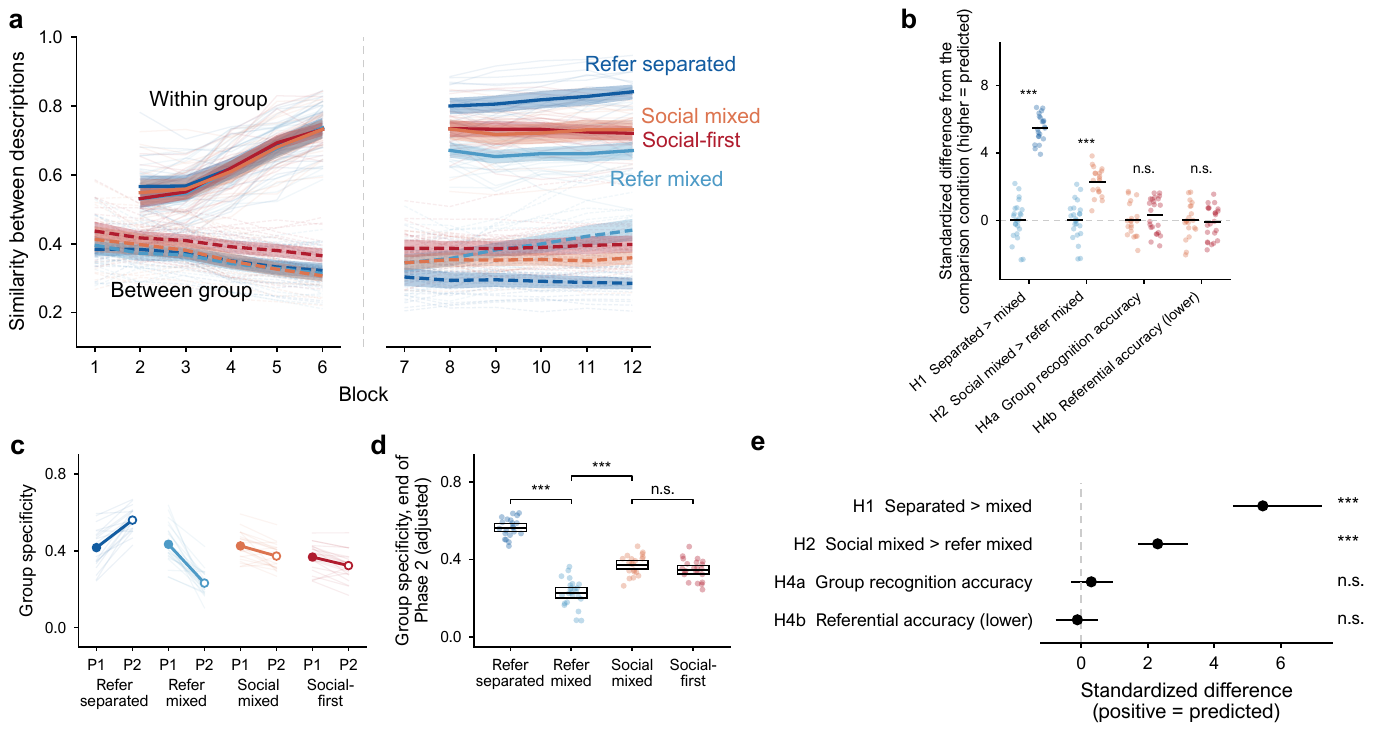}
    \caption{
        \textbf{Analyses restricted to games that retained all three original groups.}
The subset contains the \overviewNGamesThreeGroups{} games that kept three groups throughout Phase 2: \overviewNGamesThreeGroupsReferSeparated{} refer-separated, \overviewNGamesThreeGroupsReferMixed{} refer-mixed, \overviewNGamesThreeGroupsSocialMixed{} social-mixed, and \overviewNGamesThreeGroupsSocialFirst{} social-first.
\textbf{(a)} Within-group (solid) and between-group (dashed) similarity trajectories.
\textbf{(b)} Per-game values for the four Phase 2 tests in standardized units: each pair of columns shows the comparison condition on the left and the condition predicted to differ on the right, as in \autoref{fig:ed-hypothesis-tests}.
\textbf{(c)} Paired group-specificity endpoints.
\textbf{(d)} Phase 2 group-specificity adjusted for Phase 1.
\textbf{(e)} Standardized differences for the same four tests, with 95\% bootstrap intervals.
Two-tailed tests on these games: $^{***}p < .001$; n.s., $p \geq .05$. The bracket between the two social conditions in \textbf{(d)} is an exploratory comparison.
The restriction was preregistered for the Phase 2 analyses, so the Phase 1 tests (H3) are not repeated here (\autoref{tab:s-sensitivity}).
    }
    \label{fig:ed-intact-games}
\end{figure}

\begin{figure}[htbp]
    \centering
    \includegraphics[width=\textwidth,height=0.67\textheight,keepaspectratio]{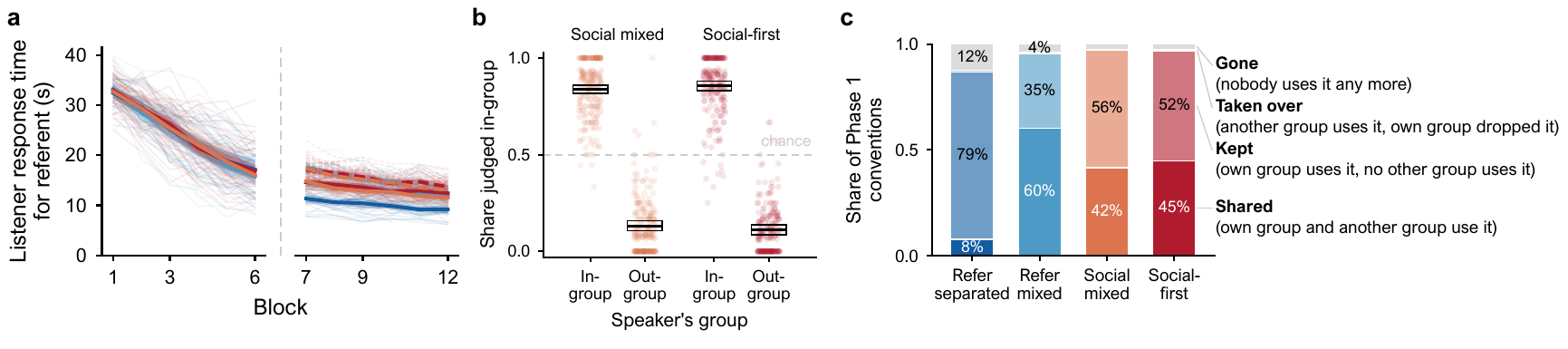}
    \caption{
        \textbf{Response times, group judgments, and what happens to convention words.}
\textbf{(a)} Response time for choosing the tangram, for in-group (solid) and out-group (dashed) speakers. Thin lines are games; bold lines and shading show pooled condition means and 95\% bootstrap intervals. The response window shortened from 45 seconds in Phase 1 to 25 seconds in Phase 2, contributing to the discontinuity.
\textbf{(b)} Each listener's share of judgments answering ``same group,'' for actual in-group and out-group speakers. Points are listeners; black lines are means and boxes are 95\% bootstrap intervals over games.
\textbf{(c)} Fate of identifiable Phase 1 convention vocabularies in the final three Phase 2 blocks. ``Shared'' means at least one own-group and one other-group description used a convention word; ``kept,'' only the own group used one; ``taken over,'' only another group used one; and ``gone,'' neither did. 
Here we only include content words shared by at least two group members' final Phase 1 descriptions and not shared by another group under the same rule. 
    }
    \label{fig:ed-other-results}
\end{figure}

\begin{figure}[htbp]
    \centering
    \includegraphics[width=\textwidth,height=0.67\textheight,keepaspectratio]{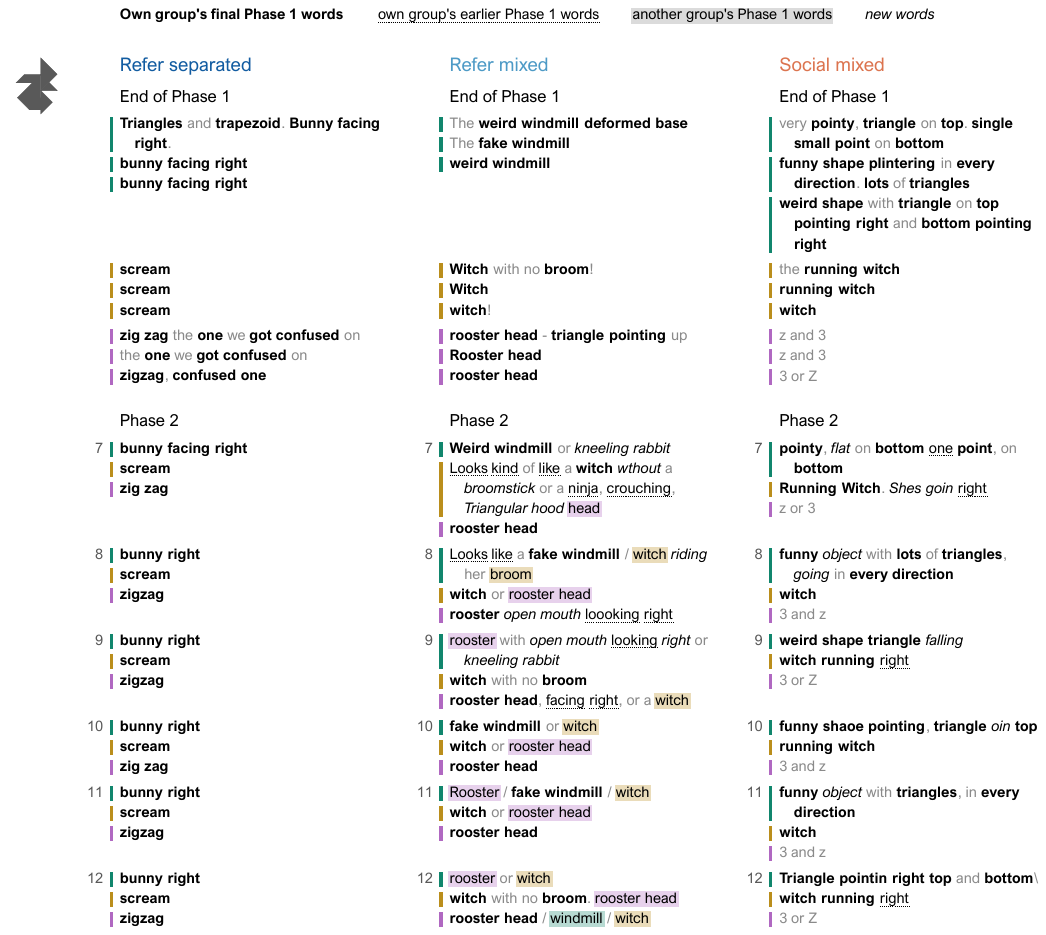}
    \caption{
        \textbf{Word sources in example games: pair 1.} Verbatim descriptions of the pictured tangram in the refer-mixed and social-mixed games from \autoref{fig:examples}a--c, alongside a refer-separated game matched to the pair on Phase 1 within- and between-group similarity. The upper section shows each speaker\textquotesingle s final Phase 1 description; the lower section shows descriptions in each Phase 2 block. Colored bars identify original groups within a game. Stopwords, single letters, and digits are gray. Note that the ``z and 3'' convention is visible in the transcript but falls outside the content-word definition.
    }
    \label{fig:ed-example1}
\end{figure}

\begin{figure}[htbp]
    \centering
    \includegraphics[width=\textwidth,height=0.67\textheight,keepaspectratio]{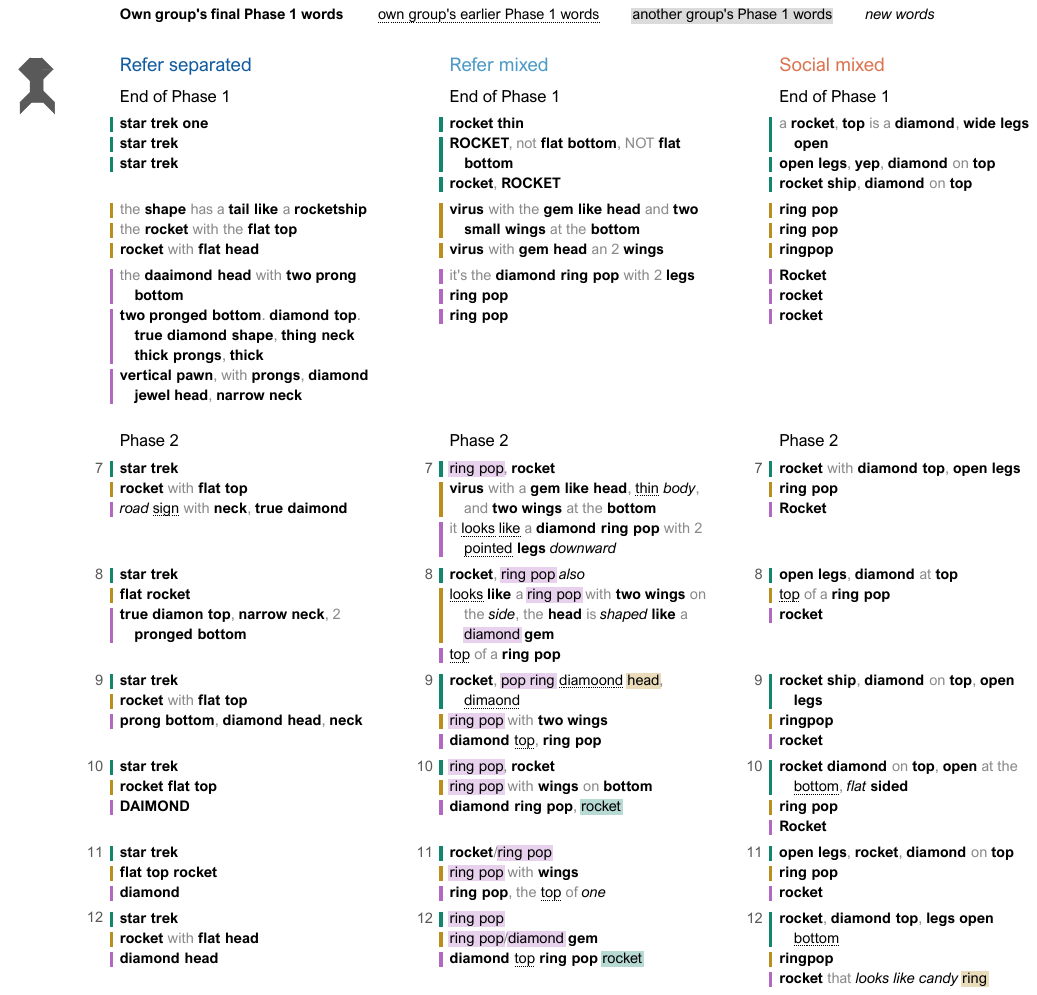}
    \caption{
        \textbf{Word sources in example games: pair 2.} 
    }
    \label{fig:ed-example2}
\end{figure}

\clearpage
\section{Supplementary Information}

\startcontents[si]
\printcontents[si]{}{2}{\setcounter{tocdepth}{3}}
\clearpage

\suppmethod{Experiment materials and participant characteristics}{sm:survey}

The survey items are listed in \autoref{tab:s-survey}, and participants' answers to its demographic questions are summarized in \autoref{tab:s-demographics}.

\begin{table}[h]
\centering
\small
\caption{\textbf{Post-test survey items.} For the `refer-separated' condition, where there is no Phase 2 group change, the questions refer to ``your group'' rather than ``your Phase 1 group.'' Age and gender were required survey fields; the other demographic questions and the two final questions were optional.}
\begin{tabular}{@{}>{\raggedright\arraybackslash}p{4.0cm}>{\raggedright\arraybackslash}p{7.6cm}>{\raggedright\arraybackslash}p{3.4cm}@{}}
\toprule
Measure & Item & Response \\
\midrule
Understanding of instructions & ``Did you understand the instructions?'' & Yes/no \\
Group identification & ``How much did you feel a sense of being a part of your Phase 1 group?'' & 7-point scale (not at all to very much) \\
Closeness & ``How close did you feel to the people in your Phase 1 group?'' & 7-point scale (not at all to very much) \\
Awareness of group-specific language & ``Did you notice your group developing its own way of describing the pictures?'' & Yes/no \\
Strategy & ``What was your strategy in the game?'' & Open-ended \\
Perceived bot use & ``Did you feel like you were playing with other humans?'' & Yes/no \\
Demographics & Age; gender; first language; race or ethnicity; highest education qualification & \\
Pay and feedback & ``Do you feel the pay was fair?''; ``Feedback, including problems you encountered.'' & Open-ended \\
\bottomrule
\end{tabular}
\label{tab:s-survey}
\sitocentry{Post-test survey items}
\end{table}

\begin{table}[h]
\centering
\small
\caption{\textbf{Participant characteristics.} Answers to the demographic questions of the post-test survey (\autoref{tab:s-survey}). Race or ethnicity and first language were optional free-text questions and are not summarized.}
\begin{tabular}{@{}lrr@{}}
\toprule
 & $n$ & \% \\
\midrule
\multicolumn{3}{@{}l}{\textit{Gender} ($n = \surveyGenderN$)} \\
Female & \surveyGenderFemale & \surveyGenderFemalePct \\
Male & \surveyGenderMale & \surveyGenderMalePct \\
Non-binary & \surveyGenderNonBinary & \surveyGenderNonBinaryPct \\
Other & \surveyGenderOther & \surveyGenderOtherPct \\
Prefer not to say & \surveyGenderNotSaid & \surveyGenderNotSaidPct \\
\addlinespace
\multicolumn{3}{@{}l}{\textit{Highest education qualification} ($n = \surveyEducationN$)} \\
Less than high school & \surveyEducationLessThanHighSchool & \surveyEducationLessThanHighSchoolPct \\
High school & \surveyEducationHighSchool & \surveyEducationHighSchoolPct \\
Some college, no degree & \surveyEducationSomeCollege & \surveyEducationSomeCollegePct \\
Bachelor's degree & \surveyEducationBachelors & \surveyEducationBachelorsPct \\
Advanced degree & \surveyEducationAdvancedDegree & \surveyEducationAdvancedDegreePct \\
\addlinespace
\multicolumn{3}{@{}l}{\textit{Age in years} ($n = \surveyAgeN$)} \\
Mean (SD) & \multicolumn{2}{r}{\surveyAgeMean{} (\surveyAgeSD)} \\
Range & \multicolumn{2}{r}{\surveyAgeMin--\surveyAgeMax} \\
\bottomrule
\end{tabular}
\label{tab:s-demographics}
\sitocentry{Participant characteristics}
\end{table}

\begin{table}[htbp]
\centering
\footnotesize
\caption{\textbf{Condition-specific instructions.} The wording participants read, with the game's values filled in. Bold and italic type are as shown to participants; passages marked ``highlighted'' appeared in a colored box.}
\begin{tabular}{@{}>{\raggedright\arraybackslash}p{2.9cm}>{\raggedright\arraybackslash}p{12.9cm}@{}}
\toprule
Condition & Text \\
\midrule
\multicolumn{2}{@{}l}{\textit{Instructions before Phase 1: the page on Phase 2}} \\
refer-separated, refer-mixed, social-mixed & After completing Phase 1 with your group, you will continue to Phase 2. Phase 2 also consists of 6 blocks. You will receive specific instructions about Phase 2 when you get there. \\
\addlinespace
social-first & After completing Phase 1 with your group, you will continue to Phase 2. Phase 2 also consists of 6 blocks.

In Phase 2, players from all groups will be \textbf{mixed together}. Every round, you will be randomly assigned to play with different players. These people may or may not be from your original group. Player identities will be hidden: everyone will appear as ``Player'' with anonymous avatars.

[Highlighted] In Phase 2, you will be primarily rewarded based on whether the other members from your Phase 1 group can use your descriptions to correctly \textbf{identify you as a member of their group.} \\
\addlinespace
\multicolumn{2}{@{}l}{\textit{Instructions before Phase 1: section added to the page on scoring}} \\
social-first & Social identification scoring (Phase 2 only). Each time a \textbf{Listener} correctly guesses whether the Speaker was in their Phase 1 group, they earn \textbf{6 points}. The \textbf{Speaker} earns up to \textbf{6 points} based on the proportion of their original group members who correctly identify them. \\
\addlinespace
\multicolumn{2}{@{}l}{\textit{Transition to Phase 2}} \\
All conditions & Great job completing Phase 1! You will now continue to Phase 2. [The condition's text, below.] Phase 2 consists of 6 blocks. Each block has 6 rounds, just like in Phase 1. \textbf{Note:} You have less time in Phase 2 (25 seconds) for the listeners to respond in each round, so please act quickly.

Listeners earn \textbf{2 points} for correctly identifying the target picture. Speakers earn up to \textbf{2 points} based on the proportion of listeners who correctly identify the target. \\
\addlinespace
refer-separated & You will continue playing the reference game with the \textbf{same group members} you played with in Phase 1. Remember to limit your messages to be about the current target picture only, and to not chat about any other topics. \\
\addlinespace
refer-mixed & In this phase, players from all groups will be \textbf{mixed together}. Every round, you will be randomly assigned to play with different players. These people may or may not be from your original group. Player identities will be hidden: Everyone will appear as ``Player'' with anonymous avatars.

Remember to limit your messages to be about the current target picture only, and to not chat about any other topics. \\
\addlinespace
social-mixed, social-first & In this phase, players from all groups will be \textbf{mixed together}. Every round, you will be randomly assigned to play with different players. These people may or may not be from your original group. Player identities will be hidden: Everyone will appear as ``Player'' with anonymous avatars.

[Highlighted] \textbf{New task:} After clicking on a picture, listeners will also guess whether the speaker was in their \textit{original group} from Phase 1. \textbf{In this phase, your score is primarily based on social guessing.} To earn the highest possible bonus, speakers should aim to be recognized by their original group members.

Remember to limit your messages to be about the current target picture only, and to not chat about any other topics.

[Added to the scoring list] Listeners earn \textbf{6 points} for correctly guessing whether the speaker was in their original group. Speakers earn up to \textbf{6 points} based on the proportion of listeners from their original group who correctly identify them. \\
\bottomrule
\end{tabular}
\label{tab:s-instructions}
\sitocentry{Condition-specific instructions}
\end{table}

\FloatBarrier
\suppmethod{Message classifier}{sm:classifier}

The message classifier used \texttt{gemini-2.5-flash} with temperature zero and batches of approximately 30 messages. 
The classifier labeled \overviewNNonReferentialMessages{} of the \overviewNSpeakerMessages{} speaker messages (\overviewPctNonReferentialMessages\%) as non-referential.
To check the labels, the first author labeled a sample of 200 speaker messages, stratified by message length and block, without seeing the condition or the classifier's label.
The prompt, which was followed by the numbered messages of the batch, read:

\begin{quote}
\footnotesize
You are classifying messages from a communication game where players describe abstract tangram images to each other.

A message is REFERENTIAL (R) if it contains ANY information — even vague or indirect — that could help identify or describe the target tangram image. When in doubt, classify as R. This includes:
\begin{itemize}
\setlength{\itemsep}{0pt}\setlength{\parskip}{0pt}
    \item Visual descriptions, even vague ones (``looks like a person kneeling'', ``this shape is weird'', ``jumbled picture'', ``this is a big jumble'')
    \item Labels or names for the tangram (``birdhouse'', ``the dancer'', ``diamond'')
    \item Metaphorical or game-related labels (``popular game item'', ``a board game piece'')
    \item Spatial descriptions (``the one with the triangle on top'')
    \item Confirmatory descriptions (``yes, the one pointing right'', ``sure diamond!'')
    \item Clarifying descriptions in response to questions (``no, the bigger one'')
    \item Questions that reference visual features (``the one with arms up?'')
    \item References to other players' conventions (``or chess piece I heard one say'', ``or cig i heard another say'')
    \item Typos or misspellings of referential content (``{[}raying'' = ``praying'')
    \item Any message containing a tangram label or convention name, even mixed with non-referential content
\end{itemize}

A message is NON-REFERENTIAL (NR) ONLY if it contains absolutely NO information that helps identify the target. This is a narrow category:
\begin{itemize}
\setlength{\itemsep}{0pt}\setlength{\parskip}{0pt}
    \item Social pleasantries (``thanks'', ``good job'', ``nice one'', ``lol'')
    \item Meta-game comments (``Is the speaker there?'', ``ready'', ``Did you see that?'')
    \item Encouragement without content (``get it'', ``you got this'')
    \item Pure acknowledgments with no tangram reference (``ok'', ``yes'', ``right'')
    \item Greetings (``hi'', ``hello'')
    \item Apologies or off-topic remarks (``sorry'', ``sorry pc crashed'')
\end{itemize}

Classify each message below. Respond with one line per message in the format: \texttt{N: R} or \texttt{N: NR}, where N is the message number.
\end{quote}

\suppmethod{Statistical models}{sm:models}

\autoref{tab:s-models} specifies the preregistered models, \autoref{tab:s-models-secondary} the secondary models, and \autoref{tab:s-models-sensitivity} the sensitivity analyses.

\begin{table}[htbp]
\centering
\footnotesize
\caption{\textbf{Specifications of the preregistered models.} Formulas are in \texttt{lme4} syntax. The models of referential accuracy, social accuracy, concreteness, and lexical uniqueness are logistic; the H1/H2 and H3a models are ordinary least-squares regressions on per-game group-specificity. The convention-formation checks test the effect of block.}
\begin{tabular}{@{}>{\raggedright\arraybackslash}p{2.2cm}>{\raggedright\arraybackslash}p{3.6cm}>{\raggedright\arraybackslash}p{6.3cm}>{\raggedright\arraybackslash}p{2.8cm}@{}}
\toprule
Analysis & Data & Formula & Planned contrast \\
\midrule
Check: description length & Phase 1; refer-separated, refer-mixed, and social-mixed & \texttt{log(utt\_length)} $\sim$ \texttt{block\_num + (block\_num | participant) + (block\_num | group) + (block\_num | tangram) + (1 | group:tangram)} & \\
Check: referential accuracy & As above & \texttt{ref\_accuracy} $\sim$ \texttt{block\_num + (block\_num | group) + (1 | tangram) + (1 | group:tangram)} & \\
Check: adjacent similarity & As above & \texttt{sim\_adjacent} $\sim$ \texttt{block\_num + (block\_num | group) + (1 | tangram) + (1 | group:tangram)} & \\
\addlinespace
H1, H2 & Games in refer-separated, refer-mixed, and social-mixed & \texttt{group\_specificity\_phase2} $\sim$ \texttt{condition + group\_specificity\_phase1} & H1: refer-separated $>$ refer-mixed; H2: social-mixed $>$ refer-mixed \\
\addlinespace
H3a & Games in social-first and social-mixed & \texttt{group\_specificity\_phase1} $\sim$ \texttt{condition} & social-first $>$ social-mixed \\
H3b: convergence rate & Social conditions; Phase 1 blocks 2--6; one mean per group, tangram, and block & \texttt{within\_group\_similarity} $\sim$ \texttt{condition * block + (block | group) + (block | tangram)} & social-first $>$ social-mixed \\
H3b: early alignment & Social conditions; block 3 only; one mean per group and tangram & \texttt{within\_group\_similarity} $\sim$ \texttt{condition + (1 | group) + (1 | tangram)} & social-first $>$ social-mixed \\
H3c: concreteness & Social conditions; content words of each participant's last available Phase 1 description of each tangram & \texttt{is\_concrete} $\sim$ \texttt{condition + (1 | game) + (1 | group) + (1 | participant) + (1 | tangram) + (1 | description)} & Lower in social-first \\
H3c: lexical uniqueness & As above & \texttt{is\_unique} $\sim$ \texttt{condition + (1 | game) + (1 | group) + (1 | participant) + (1 | tangram) + (1 | description)} & Higher in social-first \\
H3c: word frequency & Social conditions; each participant's last available Phase 1 description of each tangram & \texttt{mean\_zipf\_freq} $\sim$ \texttt{condition + (1 | game) + (1 | group) + (1 | participant) + (1 | tangram)} & Lower in social-first \\
\addlinespace
H4a & Social conditions; Phase 2 trials & \texttt{social\_correct} $\sim$ \texttt{condition + block\_num + (1 | game) + (1 | listener) + (1 | speaker) + (1 | tangram)} & social-first $>$ social-mixed \\
H4b & As above & \texttt{ref\_correct} $\sim$ \texttt{condition + block\_num + (1 | game) + (1 | listener) + (1 | speaker) + (1 | tangram)} & social-mixed $>$ social-first \\
\bottomrule
\end{tabular}
\label{tab:s-models}
\sitocentry{Specifications of the preregistered models}
\end{table}

\begin{table}[htbp]
\centering
\footnotesize
\caption{\textbf{Specifications of the secondary models.} Formulas are in \texttt{lme4} syntax. The model of referential accuracy is logistic; the regression of group-specificity on social accuracy (\autoref{fig:ed-group-specificity}c) is ordinary least squares on per-game values and was repeated with inverse-variance weights. The description-length model tests the effect of block. The referential accuracy model was fit without the correlations between random effects and without the by-game block slope, which the simplification procedure removed (Methods). The results are in \autoref{tab:s-secondary}.}
\begin{tabular}{@{}>{\raggedright\arraybackslash}p{2.2cm}>{\raggedright\arraybackslash}p{3.6cm}>{\raggedright\arraybackslash}p{6.3cm}>{\raggedright\arraybackslash}p{2.8cm}@{}}
\toprule
Analysis & Data & Formula & Planned contrast \\
\midrule
Semantic change & All conditions; each participant's last Phase 1 and last Phase 2 descriptions of each tangram & \texttt{sim\_phase1\_phase2} $\sim$ \texttt{condition + (1 | game) + (1 | group) + (1 | participant) + (1 | tangram)} & refer-separated $>$ refer-mixed; social-mixed $>$ refer-mixed \\
\addlinespace
Phase 2 referential accuracy & All conditions; Phase 2 trials & \texttt{ref\_correct} $\sim$ \texttt{condition * block\_num + (block\_num | game) + (block\_num | listener) + (1 | tangram) + (1 | game:tangram)} & refer-separated $>$ refer-mixed $>$ social-mixed $>$ social-first; increase over blocks \\
\addlinespace
Phase 2 description length & All conditions; Phase 2 descriptions & \texttt{log(utt\_length)} $\sim$ \texttt{condition * block\_num + (block\_num | game) + (1 | group) + (1 | participant) + (block\_num | tangram) + (1 | group:tangram)} & \\
\addlinespace
In-group advantage & Social conditions; one score per listener, Phase 2 referential accuracy with in-group speakers minus accuracy with out-group speakers & \texttt{advantage} $\sim$ \texttt{condition + (1 | game)} & social-first $-$ social-mixed \\
\addlinespace
Group-specificity and social accuracy & Games in social-first and social-mixed; each game's mean Phase 2 social accuracy & \texttt{group\_specificity\_phase2} $\sim$ \texttt{social\_accuracy + group\_specificity\_phase1} & Coefficient of \texttt{social\_accuracy} $>$ 0 \\
\bottomrule
\end{tabular}
\label{tab:s-models-secondary}
\sitocentry{Specifications of the secondary models}
\end{table}

\begin{table}[htbp]
\centering
\footnotesize
\caption{\textbf{Specifications of the sensitivity analyses.} Each analysis refits the models of \autoref{tab:s-models} for the tests listed, with the change shown. Formulas are in \texttt{lme4} syntax. \texttt{length\_diff} and \texttt{mean\_length} are the absolute difference and the mean of the two descriptions' word counts. \texttt{active\_groups} is the minimum number of groups in which Phase 2 rounds were played; it and \texttt{tangram\_set} are categorical. The results are in \autoref{tab:s-sensitivity} and \autoref{tab:s-sensitivity-phase-one}. $^\dagger$Not preregistered.}
\begin{tabular}{@{}>{\raggedright\arraybackslash}p{2.6cm}>{\raggedright\arraybackslash}p{1.7cm}>{\raggedright\arraybackslash}p{3.4cm}>{\raggedright\arraybackslash}p{7.2cm}@{}}
\toprule
Analysis & Tests & Data & Formula \\
\midrule
Inverse-variance weights & H1, H2, H3a & As in the primary analysis & As in the primary analysis, by weighted least squares with weights $1/\text{SE}^2$ of the outcome's group-specificity estimates \\
\addlinespace
Content-word Jaccard similarity & H1, H2, H3a, H3b & Group-specificity and within-group similarity computed from Jaccard similarity & As in the primary analysis \\
\addlinespace
Adjusted for description length & H1, H2 & Group-specificity from a per-game model with the length terms & Per-game model: \texttt{similarity} $\sim$ \texttt{same\_group + length\_diff + mean\_length + (1 | tangram) + (1 | speaker\_pair)}; H1/H2 model as in the primary analysis \\
\addlinespace
Games retaining three original groups & H1, H2, H4a, H4b & Games that kept all three original groups throughout Phase 2 & As in the primary analysis \\
\addlinespace
Active-group covariate & H1, H2 & As in the primary analysis & \texttt{group\_specificity\_phase2} $\sim$ \texttt{condition + group\_specificity\_phase1 + active\_groups} \\
 & H4a, H4b & & \texttt{social\_correct} or \texttt{ref\_correct} $\sim$ \texttt{condition + block\_num + active\_groups + (1 | game) + (1 | listener) + (1 | speaker) + (1 | tangram)} \\
\addlinespace
Tangram-set covariate$^\dagger$ & H1, H2 & As in the primary analysis & \texttt{group\_specificity\_phase2} $\sim$ \texttt{condition + group\_specificity\_phase1 + tangram\_set} \\
 & H4a, H4b & & \texttt{social\_correct} or \texttt{ref\_correct} $\sim$ \texttt{condition + block\_num + tangram\_set + (1 | game) + (1 | listener) + (1 | speaker) + (1 | tangram)} \\
\addlinespace
Late answers excluded$^\dagger$ & H4a, H4b & Late answers removed rather than coded as incorrect & As in the primary analysis \\
\bottomrule
\end{tabular}
\label{tab:s-models-sensitivity}
\sitocentry{Specifications of the sensitivity analyses}
\end{table}

\clearpage
\subsection{Supplementary Results}

\autoref{tab:s-descriptives} describes the primary outcome by condition, \autoref{tab:s-tests} reports every preregistered test, \autoref{tab:s-sensitivity} and \autoref{tab:s-sensitivity-phase-one} the sensitivity analyses, \autoref{tab:s-secondary} the secondary analyses, and \autoref{tab:s-opportunities} the listener response opportunities behind the accuracy outcomes.

\begin{table}[htbp]
\centering
\footnotesize
\caption{\textbf{Group-specificity by condition.} The number of games with an estimate and the mean and standard deviation of the per-game group-specificity coefficient at the end of each phase. The change is the mean difference between Phase 2 and Phase 1 over the games with both estimates, with a 95\% bootstrap interval over games. The standardized differences are Cohen's $d$ with a pooled standard deviation and 95\% confidence intervals, computed from the per-game estimates of the games in each test without adjustment for Phase 1 (Phase 2 estimates for H1 and H2, Phase 1 estimates for H3a).}
\begin{tabular}{@{}lccccccc@{}}
\toprule
 & \multicolumn{3}{c}{End of Phase 1} & \multicolumn{3}{c}{End of Phase 2} & \\
\cmidrule(lr){2-4}\cmidrule(lr){5-7}
Condition & $n$ & Mean & SD & $n$ & Mean & SD & Change [95\% CI] \\
\midrule
refer-separated & \exploratoryPhaseOneGsReferSeparatedN & \exploratoryPhaseOneGsReferSeparatedMean & \exploratoryPhaseOneGsReferSeparatedSD & \exploratoryPhaseTwoGsReferSeparatedN & \exploratoryPhaseTwoGsReferSeparatedMean & \exploratoryPhaseTwoGsReferSeparatedSD & $\exploratoryGsChangeReferSeparatedMean$ $[\exploratoryGsChangeReferSeparatedLo, \exploratoryGsChangeReferSeparatedHi]$ \\
refer-mixed & \exploratoryPhaseOneGsReferMixedN & \exploratoryPhaseOneGsReferMixedMean & \exploratoryPhaseOneGsReferMixedSD & \exploratoryPhaseTwoGsReferMixedN & \exploratoryPhaseTwoGsReferMixedMean & \exploratoryPhaseTwoGsReferMixedSD & $\exploratoryGsChangeReferMixedMean$ $[\exploratoryGsChangeReferMixedLo, \exploratoryGsChangeReferMixedHi]$ \\
social-mixed & \exploratoryPhaseOneGsSocialMixedN & \exploratoryPhaseOneGsSocialMixedMean & \exploratoryPhaseOneGsSocialMixedSD & \exploratoryPhaseTwoGsSocialMixedN & \exploratoryPhaseTwoGsSocialMixedMean & \exploratoryPhaseTwoGsSocialMixedSD & $\exploratoryGsChangeSocialMixedMean$ $[\exploratoryGsChangeSocialMixedLo, \exploratoryGsChangeSocialMixedHi]$ \\
social-first & \exploratoryPhaseOneGsSocialFirstN & \exploratoryPhaseOneGsSocialFirstMean & \exploratoryPhaseOneGsSocialFirstSD & \exploratoryPhaseTwoGsSocialFirstN & \exploratoryPhaseTwoGsSocialFirstMean & \exploratoryPhaseTwoGsSocialFirstSD & $\exploratoryGsChangeSocialFirstMean$ $[\exploratoryGsChangeSocialFirstLo, \exploratoryGsChangeSocialFirstHi]$ \\
\midrule
\multicolumn{8}{@{}l}{\textit{Standardized differences}} \\
\multicolumn{5}{@{}l}{H1: refer-separated $-$ refer-mixed, end of Phase 2} & \multicolumn{3}{l}{$d = \primaryHOneCohenD$ $[\primaryHOneCohenDLo, \primaryHOneCohenDHi]$} \\
\multicolumn{5}{@{}l}{H2: social-mixed $-$ refer-mixed, end of Phase 2} & \multicolumn{3}{l}{$d = \primaryHTwoCohenD$ $[\primaryHTwoCohenDLo, \primaryHTwoCohenDHi]$} \\
\multicolumn{5}{@{}l}{H3a: social-first $-$ social-mixed, end of Phase 1} & \multicolumn{3}{l}{$d = \primaryHThreeACohenD$ $[\primaryHThreeACohenDLo, \primaryHThreeACohenDHi]$} \\
\bottomrule
\end{tabular}
\label{tab:s-descriptives}
\sitocentry{Group-specificity by condition}
\end{table}

\begin{table}[htbp]
\centering
\footnotesize
\caption{\textbf{Preregistered tests.} Estimates with 95\% confidence intervals, test statistics, and two-tailed $p$-values. Contrasts are signed so that the predicted direction is positive, or an odds ratio above 1, except for H3c, where the estimate is social-first minus social-mixed and the prediction was negative for concreteness and word frequency and positive for lexical uniqueness. Degrees of freedom of the mixed-effects models are Satterthwaite approximations; the logistic models give $z$ statistics, for H4 on the log odds ratio. H1 and H2 were estimated on \primaryNGamesHOneTwo{} games, H3a on \primaryNGamesHThreeA{} games, and H4a and H4b on \primaryNSocialOpportunities{} listener response opportunities. Bayes factors were computed for the nonsignificant contrasts among H1, H2, H3a, H4a, and H4b.}
\setlength{\tabcolsep}{4pt}
\begin{tabular}{@{}lccccc@{}}
\toprule
Test & Estimate & 95\% CI & Statistic & $p$ & BF$_{10}$ \\
\midrule
\multicolumn{6}{@{}l}{\textit{Convention-formation checks: change per Phase 1 block}} \\
Description length (log words) & $\checksLengthEst$ & $[\checksLengthLo, \checksLengthHi]$ & $t(\checksLengthDf) = \checksLengthStat$ & $\checksLengthP$ & \\
Referential accuracy (log odds) & $\checksAccuracyEst$ & $[\checksAccuracyLo, \checksAccuracyHi]$ & $z = \checksAccuracyStat$ & $\checksAccuracyP$ & \\
Adjacent-description similarity & $\checksAdjacentEst$ & $[\checksAdjacentLo, \checksAdjacentHi]$ & $t(\checksAdjacentDf) = \checksAdjacentStat$ & $\checksAdjacentP$ & \\
\addlinespace
\multicolumn{6}{@{}l}{\textit{Phase 2 group-specificity, adjusted for Phase 1}} \\
H1: refer-separated $-$ refer-mixed & $\primaryHOneEst$ & $[\primaryHOneLo, \primaryHOneHi]$ & $t(\primaryHOneDf) = \primaryHOneStat$ & $\primaryHOneP$ & \\
H2: social-mixed $-$ refer-mixed & $\primaryHTwoEst$ & $[\primaryHTwoLo, \primaryHTwoHi]$ & $t(\primaryHTwoDf) = \primaryHTwoStat$ & $\primaryHTwoP$ & \\
\addlinespace
\multicolumn{6}{@{}l}{\textit{Phase 1 conventions: social-first $-$ social-mixed}} \\
H3a: group-specificity & $\primaryHThreeAEst$ & $[\primaryHThreeALo, \primaryHThreeAHi]$ & $t(\primaryHThreeADf) = \primaryHThreeAStat$ & $\primaryHThreeAP$ & $\primaryHThreeABF$ \\
H3b: change in within-group similarity per block & $\primaryHThreeBEst$ & $[\primaryHThreeBLo, \primaryHThreeBHi]$ & $t(\primaryHThreeBDf) = \primaryHThreeBStat$ & $\primaryHThreeBP$ & \\
H3b: within-group similarity at block 3 & $\primaryHThreeBBlockThreeEst$ & $[\primaryHThreeBBlockThreeLo, \primaryHThreeBBlockThreeHi]$ & $t(\primaryHThreeBBlockThreeDf) = \primaryHThreeBBlockThreeStat$ & $\primaryHThreeBBlockThreeP$ & \\
H3c: concreteness (log odds) & $\primaryHThreeCConcreteEst$ & $[\primaryHThreeCConcreteLo, \primaryHThreeCConcreteHi]$ & $z = \primaryHThreeCConcreteStat$ & $\primaryHThreeCConcreteP$ & \\
H3c: lexical uniqueness (log odds) & $\primaryHThreeCUniqueEst$ & $[\primaryHThreeCUniqueLo, \primaryHThreeCUniqueHi]$ & $z = \primaryHThreeCUniqueStat$ & $\primaryHThreeCUniqueP$ & \\
H3c: word frequency (Zipf) & $\primaryHThreeCFreqEst$ & $[\primaryHThreeCFreqLo, \primaryHThreeCFreqHi]$ & $t(\primaryHThreeCFreqDf) = \primaryHThreeCFreqStat$ & $\primaryHThreeCFreqP$ & \\
\addlinespace
\multicolumn{6}{@{}l}{\textit{Phase 2 accuracy: odds ratios}} \\
H4a: social identification, social-first / social-mixed & $\primaryHFourAEst$ & $[\primaryHFourALo, \primaryHFourAHi]$ & $z = \primaryHFourAStat$ & $\primaryHFourAP$ & $\primaryHFourABF$ \\
H4b: reference, social-mixed / social-first & $\primaryHFourBEst$ & $[\primaryHFourBLo, \primaryHFourBHi]$ & $z = \primaryHFourBStat$ & $\primaryHFourBP$ & $\primaryHFourBBF$ \\
\bottomrule
\end{tabular}
\label{tab:s-tests}
\sitocentry{Preregistered tests}
\end{table}

\begin{table}[htbp]
\centering
\footnotesize
\caption{\textbf{Sensitivity analyses of the Phase 2 tests.} The contrasts of \autoref{tab:s-tests}, on the same scales, under each sensitivity analysis (\autoref{tab:s-models-sensitivity}). Restricting to games that retained three original groups left \primaryNGamesThreeGroups{} of the \primaryNGamesHOneTwo{} games in the H1 and H2 model. $^\dagger$Not preregistered.}
\begin{tabular}{@{}lccc@{}}
\toprule
Analysis & Estimate & 95\% CI & $p$ \\
\midrule
\multicolumn{4}{@{}l}{\textit{H1: refer-separated $-$ refer-mixed}} \\
Primary analysis & $\primaryHOneEst$ & $[\primaryHOneLo, \primaryHOneHi]$ & $\primaryHOneP$ \\
Inverse-variance weights & $\primaryHOneWlsEst$ & $[\primaryHOneWlsLo, \primaryHOneWlsHi]$ & $\primaryHOneWlsP$ \\
Content-word Jaccard similarity & $\primaryHOneJaccardEst$ & $[\primaryHOneJaccardLo, \primaryHOneJaccardHi]$ & $\primaryHOneJaccardP$ \\
Adjusted for description length & $\primaryHOneLengthAdjustedEst$ & $[\primaryHOneLengthAdjustedLo, \primaryHOneLengthAdjustedHi]$ & $\primaryHOneLengthAdjustedP$ \\
Games retaining three original groups & $\primaryHOneThreeGroupsEst$ & $[\primaryHOneThreeGroupsLo, \primaryHOneThreeGroupsHi]$ & $\primaryHOneThreeGroupsP$ \\
Active-group covariate & $\primaryHOneActiveGroupsEst$ & $[\primaryHOneActiveGroupsLo, \primaryHOneActiveGroupsHi]$ & $\primaryHOneActiveGroupsP$ \\
Tangram-set covariate$^\dagger$ & $\primaryHOneTangramSetEst$ & $[\primaryHOneTangramSetLo, \primaryHOneTangramSetHi]$ & $\primaryHOneTangramSetP$ \\
\addlinespace
\multicolumn{4}{@{}l}{\textit{H2: social-mixed $-$ refer-mixed}} \\
Primary analysis & $\primaryHTwoEst$ & $[\primaryHTwoLo, \primaryHTwoHi]$ & $\primaryHTwoP$ \\
Inverse-variance weights & $\primaryHTwoWlsEst$ & $[\primaryHTwoWlsLo, \primaryHTwoWlsHi]$ & $\primaryHTwoWlsP$ \\
Content-word Jaccard similarity & $\primaryHTwoJaccardEst$ & $[\primaryHTwoJaccardLo, \primaryHTwoJaccardHi]$ & $\primaryHTwoJaccardP$ \\
Adjusted for description length & $\primaryHTwoLengthAdjustedEst$ & $[\primaryHTwoLengthAdjustedLo, \primaryHTwoLengthAdjustedHi]$ & $\primaryHTwoLengthAdjustedP$ \\
Games retaining three original groups & $\primaryHTwoThreeGroupsEst$ & $[\primaryHTwoThreeGroupsLo, \primaryHTwoThreeGroupsHi]$ & $\primaryHTwoThreeGroupsP$ \\
Active-group covariate & $\primaryHTwoActiveGroupsEst$ & $[\primaryHTwoActiveGroupsLo, \primaryHTwoActiveGroupsHi]$ & $\primaryHTwoActiveGroupsP$ \\
Tangram-set covariate$^\dagger$ & $\primaryHTwoTangramSetEst$ & $[\primaryHTwoTangramSetLo, \primaryHTwoTangramSetHi]$ & $\primaryHTwoTangramSetP$ \\
\addlinespace
\multicolumn{4}{@{}l}{\textit{H4a: social identification, social-first / social-mixed}} \\
Primary analysis & $\primaryHFourAEst$ & $[\primaryHFourALo, \primaryHFourAHi]$ & $\primaryHFourAP$ \\
Games retaining three original groups & $\primaryHFourAThreeGroupsEst$ & $[\primaryHFourAThreeGroupsLo, \primaryHFourAThreeGroupsHi]$ & $\primaryHFourAThreeGroupsP$ \\
Active-group covariate & $\primaryHFourAActiveGroupsEst$ & $[\primaryHFourAActiveGroupsLo, \primaryHFourAActiveGroupsHi]$ & $\primaryHFourAActiveGroupsP$ \\
Tangram-set covariate$^\dagger$ & $\primaryHFourATangramSetEst$ & $[\primaryHFourATangramSetLo, \primaryHFourATangramSetHi]$ & $\primaryHFourATangramSetP$ \\
Late answers excluded$^\dagger$ & $\primaryHFourALateDroppedEst$ & $[\primaryHFourALateDroppedLo, \primaryHFourALateDroppedHi]$ & $\primaryHFourALateDroppedP$ \\
\addlinespace
\multicolumn{4}{@{}l}{\textit{H4b: reference, social-mixed / social-first}} \\
Primary analysis & $\primaryHFourBEst$ & $[\primaryHFourBLo, \primaryHFourBHi]$ & $\primaryHFourBP$ \\
Games retaining three original groups & $\primaryHFourBThreeGroupsEst$ & $[\primaryHFourBThreeGroupsLo, \primaryHFourBThreeGroupsHi]$ & $\primaryHFourBThreeGroupsP$ \\
Active-group covariate & $\primaryHFourBActiveGroupsEst$ & $[\primaryHFourBActiveGroupsLo, \primaryHFourBActiveGroupsHi]$ & $\primaryHFourBActiveGroupsP$ \\
Tangram-set covariate$^\dagger$ & $\primaryHFourBTangramSetEst$ & $[\primaryHFourBTangramSetLo, \primaryHFourBTangramSetHi]$ & $\primaryHFourBTangramSetP$ \\
Late answers excluded$^\dagger$ & $\primaryHFourBLateDroppedEst$ & $[\primaryHFourBLateDroppedLo, \primaryHFourBLateDroppedHi]$ & $\primaryHFourBLateDroppedP$ \\
\bottomrule
\end{tabular}
\label{tab:s-sensitivity}
\sitocentry{Sensitivity analyses of the Phase 2 tests}
\end{table}

\begin{table}[htbp]
\centering
\footnotesize
\caption{\textbf{Sensitivity analyses of the Phase 1 tests.} The H3a and H3b contrasts of \autoref{tab:s-tests} (social-first minus social-mixed), on the same scales, under each sensitivity analysis (\autoref{tab:s-models-sensitivity}).}
\begin{tabular}{@{}lccc@{}}
\toprule
Analysis & Estimate & 95\% CI & $p$ \\
\midrule
\multicolumn{4}{@{}l}{\textit{H3a: group-specificity}} \\
Primary analysis & $\primaryHThreeAEst$ & $[\primaryHThreeALo, \primaryHThreeAHi]$ & $\primaryHThreeAP$ \\
Inverse-variance weights & $\primaryHThreeAWlsEst$ & $[\primaryHThreeAWlsLo, \primaryHThreeAWlsHi]$ & $\primaryHThreeAWlsP$ \\
Content-word Jaccard similarity & $\primaryHThreeAJaccardEst$ & $[\primaryHThreeAJaccardLo, \primaryHThreeAJaccardHi]$ & $\primaryHThreeAJaccardP$ \\
\addlinespace
\multicolumn{4}{@{}l}{\textit{H3b: change in within-group similarity per block}} \\
Primary analysis & $\primaryHThreeBEst$ & $[\primaryHThreeBLo, \primaryHThreeBHi]$ & $\primaryHThreeBP$ \\
Content-word Jaccard similarity & $\primaryHThreeBJaccardEst$ & $[\primaryHThreeBJaccardLo, \primaryHThreeBJaccardHi]$ & $\primaryHThreeBJaccardP$ \\
\addlinespace
\multicolumn{4}{@{}l}{\textit{H3b: within-group similarity at block 3}} \\
Primary analysis & $\primaryHThreeBBlockThreeEst$ & $[\primaryHThreeBBlockThreeLo, \primaryHThreeBBlockThreeHi]$ & $\primaryHThreeBBlockThreeP$ \\
Content-word Jaccard similarity & $\primaryHThreeBBlockThreeJaccardEst$ & $[\primaryHThreeBBlockThreeJaccardLo, \primaryHThreeBBlockThreeJaccardHi]$ & $\primaryHThreeBBlockThreeJaccardP$ \\
\bottomrule
\end{tabular}
\label{tab:s-sensitivity-phase-one}
\sitocentry{Sensitivity analyses of the Phase 1 tests}
\end{table}

\begin{table}[htbp]
\centering
\footnotesize
\caption{\textbf{Secondary analyses.} Estimates with 95\% confidence intervals and two-tailed $p$-values from the models specified in \autoref{tab:s-models-secondary}. The in-group advantage was computed for \secondaryIngroupListeners{} listeners in \secondaryIngroupGames{} games, and the association with social accuracy was estimated on \secondaryGsSocialNGames{} games.}
\begin{tabular}{@{}lccc@{}}
\toprule
Analysis & Estimate & 95\% CI & $p$ \\
\midrule
\multicolumn{4}{@{}l}{\textit{Similarity between a speaker's final Phase 1 and final Phase 2 descriptions}} \\
refer-separated $-$ refer-mixed & $\secondarySemanticSepVsMixedEst$ & $[\secondarySemanticSepVsMixedLo, \secondarySemanticSepVsMixedHi]$ & $\secondarySemanticSepVsMixedP$ \\
social-mixed $-$ refer-mixed & $\secondarySemanticSocialVsMixedEst$ & $[\secondarySemanticSocialVsMixedLo, \secondarySemanticSocialVsMixedHi]$ & $\secondarySemanticSocialVsMixedP$ \\
\addlinespace
\multicolumn{4}{@{}l}{\textit{Phase 2 referential accuracy (log odds)}} \\
refer-separated $-$ refer-mixed & $\secondaryAccSepVsMixedEst$ & $[\secondaryAccSepVsMixedLo, \secondaryAccSepVsMixedHi]$ & $\secondaryAccSepVsMixedP$ \\
refer-mixed $-$ social-mixed & $\secondaryAccMixedVsSocialEst$ & $[\secondaryAccMixedVsSocialLo, \secondaryAccMixedVsSocialHi]$ & $\secondaryAccMixedVsSocialP$ \\
social-mixed $-$ social-first & $\secondaryAccSocialVsSocialFirstEst$ & $[\secondaryAccSocialVsSocialFirstLo, \secondaryAccSocialVsSocialFirstHi]$ & $\secondaryAccSocialVsSocialFirstP$ \\
Change per block, averaged over conditions & $\secondaryAccBlockEst$ & $[\secondaryAccBlockLo, \secondaryAccBlockHi]$ & $\secondaryAccBlockP$ \\
\addlinespace
\multicolumn{4}{@{}l}{\textit{Phase 2 description length (log words)}} \\
Change per block, averaged over conditions & $\secondaryLengthBlockEst$ & $[\secondaryLengthBlockLo, \secondaryLengthBlockHi]$ & $\secondaryLengthBlockP$ \\
\addlinespace
\multicolumn{4}{@{}l}{\textit{Listeners' in-group advantage in referential accuracy}} \\
social-first $-$ social-mixed & $\secondaryIngroupAmplifyEst$ & $[\secondaryIngroupAmplifyLo, \secondaryIngroupAmplifyHi]$ & $\secondaryIngroupAmplifyP$ \\
\addlinespace
\multicolumn{4}{@{}l}{\textit{Phase 2 group-specificity and social accuracy, adjusted for Phase 1 group-specificity}} \\
Coefficient of social accuracy & $\secondaryGsSocialEst$ & $[\secondaryGsSocialLo, \secondaryGsSocialHi]$ & $\secondaryGsSocialP$ \\
With inverse-variance weights & $\secondaryGsSocialWlsEst$ & $[\secondaryGsSocialWlsLo, \secondaryGsSocialWlsHi]$ & $\secondaryGsSocialWlsP$ \\
\bottomrule
\end{tabular}
\label{tab:s-secondary}
\sitocentry{Secondary analyses}
\end{table}

\begin{table}[htbp]
\centering
\footnotesize
\caption{\textbf{Listener response opportunities.} Scored response opportunities for each task, phase, and condition (Methods). On time, the proportion answered by the scoring cutoff; late, the number of answers that arrived after it, which were coded as incorrect; accuracy, the proportion correct over all opportunities and among on-time answers.}
\begin{tabular}{@{}lccccc@{}}
\toprule
 & Opportunities & On time & Late & Accuracy & Accuracy, on-time answers \\
\midrule
\multicolumn{6}{@{}l}{\textit{Referential task, Phase 1}} \\
refer-separated & \overviewRefPhaseOneReferSeparatedScored & \overviewRefPhaseOneReferSeparatedOnTimeRate & \overviewRefPhaseOneReferSeparatedLate & \overviewRefPhaseOneReferSeparatedAccuracy & \overviewRefPhaseOneReferSeparatedAccuracyOnTime \\
refer-mixed & \overviewRefPhaseOneReferMixedScored & \overviewRefPhaseOneReferMixedOnTimeRate & \overviewRefPhaseOneReferMixedLate & \overviewRefPhaseOneReferMixedAccuracy & \overviewRefPhaseOneReferMixedAccuracyOnTime \\
social-mixed & \overviewRefPhaseOneSocialMixedScored & \overviewRefPhaseOneSocialMixedOnTimeRate & \overviewRefPhaseOneSocialMixedLate & \overviewRefPhaseOneSocialMixedAccuracy & \overviewRefPhaseOneSocialMixedAccuracyOnTime \\
social-first & \overviewRefPhaseOneSocialFirstScored & \overviewRefPhaseOneSocialFirstOnTimeRate & \overviewRefPhaseOneSocialFirstLate & \overviewRefPhaseOneSocialFirstAccuracy & \overviewRefPhaseOneSocialFirstAccuracyOnTime \\
\addlinespace
\multicolumn{6}{@{}l}{\textit{Referential task, Phase 2}} \\
refer-separated & \overviewRefPhaseTwoReferSeparatedScored & \overviewRefPhaseTwoReferSeparatedOnTimeRate & \overviewRefPhaseTwoReferSeparatedLate & \overviewRefPhaseTwoReferSeparatedAccuracy & \overviewRefPhaseTwoReferSeparatedAccuracyOnTime \\
refer-mixed & \overviewRefPhaseTwoReferMixedScored & \overviewRefPhaseTwoReferMixedOnTimeRate & \overviewRefPhaseTwoReferMixedLate & \overviewRefPhaseTwoReferMixedAccuracy & \overviewRefPhaseTwoReferMixedAccuracyOnTime \\
social-mixed & \overviewRefPhaseTwoSocialMixedScored & \overviewRefPhaseTwoSocialMixedOnTimeRate & \overviewRefPhaseTwoSocialMixedLate & \overviewRefPhaseTwoSocialMixedAccuracy & \overviewRefPhaseTwoSocialMixedAccuracyOnTime \\
social-first & \overviewRefPhaseTwoSocialFirstScored & \overviewRefPhaseTwoSocialFirstOnTimeRate & \overviewRefPhaseTwoSocialFirstLate & \overviewRefPhaseTwoSocialFirstAccuracy & \overviewRefPhaseTwoSocialFirstAccuracyOnTime \\
\addlinespace
\multicolumn{6}{@{}l}{\textit{Social task, Phase 2}} \\
social-mixed & \overviewSocialPhaseTwoSocialMixedScored & \overviewSocialPhaseTwoSocialMixedOnTimeRate & \overviewSocialPhaseTwoSocialMixedLate & \overviewSocialPhaseTwoSocialMixedAccuracy & \overviewSocialPhaseTwoSocialMixedAccuracyOnTime \\
social-first & \overviewSocialPhaseTwoSocialFirstScored & \overviewSocialPhaseTwoSocialFirstOnTimeRate & \overviewSocialPhaseTwoSocialFirstLate & \overviewSocialPhaseTwoSocialFirstAccuracy & \overviewSocialPhaseTwoSocialFirstAccuracyOnTime \\
\bottomrule
\end{tabular}
\label{tab:s-opportunities}
\sitocentry{Listener response opportunities}
\end{table}

\end{document}